\documentclass[
 reprint,
 showpacs, preprintnumbers,
 amsmath, amssymb,
 aps,
 pra,
 floatfix,
 superscriptaddress
]{revtex4-2}

\usepackage{graphicx}
\usepackage{tikz}
\usepackage{xcolor}
\usetikzlibrary{arrows}

\makeatletter
\newcommand{\colorcaption}[2][]{%
  \begingroup%
  \renewcommand{\@caption@fignum@sep}{ (Color online). }%
  \caption[#1]{#2}%
  \endgroup%
}
\makeatother

\makeatletter
\def\maketag@@@#1{\hbox{\m@th\normalfont\normalsize#1}}
\makeatother

\usepackage{dcolumn}
\usepackage{bm}
\usepackage{bbm}
\usepackage{upgreek}
\usepackage{hyperref}
\usepackage{blindtext}
\usepackage{hyphsubst}

\usepackage{changes}

\usepackage{dsfont}

\usepackage{newtxtext,newtxmath}

\definecolor{darkgreen}{RGB}{0 100 0}

\newcommand{\Sect}[1]{\textcolor{blue}{#1}}

\usepackage{pdfpages}
\makeatletter
\AtBeginDocument{\let\LS@rot\@undefined}
\makeatother

\begin{document}

	\preprint{}


	\title{Superconducting CISS effect: Hidden nonreciprocity in chiral ferromagnet/superconductor~junctions}
	
	\author{Andreas Costa}%
	\email[Corresponding author: ]{andreas.costa@physik.uni-regensburg.de}
 	\affiliation{Institute for Theoretical Physics, University of Regensburg, 93040 Regensburg, Germany}

 	\author{Jaroslav Fabian}%
 	\affiliation{Institute for Theoretical Physics, University of Regensburg, 93040 Regensburg, Germany}
    \affiliation{Halle-Berlin-Regensburg Cluster of Excellence CCE, University of Regensburg, 93040 Regensburg, Germany}


    
    \begin{abstract}
    In normal two-terminal conductors, reciprocity forbids magnetization-odd conductance at arbitrary bias within the elastic single-particle scattering picture.
    This constraint challenges the interpretation of chirality-induced spin selectivity~(CISS), typically observed in molecular junctions and reflecting the interplay between magnetization and chiral spin-orbit coupling. 
    We identify a loophole when one terminal is superconducting. 
    Electrons, holes, and quasiparticles effectively constitute three ``hidden'' terminals, lifting the two-terminal reciprocity constraint. 
    The conductance of ferromagnet/superconductor junctions can then be odd in the magnetization (and bias) whenever all three channels are open, most prominently at biases near the superconducting gap edge, while the zero-bias conductance remains reciprocal. 
    We demonstrate this superconducting CISS effect by calculating the nonreciprocal conductance of a model junction comprising a magnetized conductor with chiral spin-orbit coupling in contact with an $ s $-wave superconductor. 
    The effect requires noncollinearity between spin-orbit and exchange fields, and peaks at oblique magnetization angles. 
    \end{abstract}
    
    
    \maketitle
    

    \paragraph*{\Sect{Introduction.}}
    Chirality-induced spin selectivity~(CISS) refers to the spin-dependent response of chiral molecules and materials~\cite{Goehler2011,Naaman2012,Bloom2024}. 
    Particularly striking is the observation that opposite enantiomers favor opposite spin polarizations, and that the conductance through a chiral molecule in two-terminal devices depends on the sign of the magnetization of a ferromagnetic electrode, with the sign of this magnetoresistance reversing with handedness~\cite{Xie2011,*Xie2011Erratum}.

    Whether such magnetization-dependent two-terminal signals can arise from CISS, particularly in linear response, has been intensively debated~\cite{Yang2019,Naaman2020,Yang2020,Evers2022,Foo2025,Sala2026}, since the conductance cannot depend on the sign of the magnetization in a two-terminal junction [with one ferromagnetic~(F) and one normal~(N) terminal] with elastic transport at any bias in the single-electron picture~\cite{Datta_1995}. 
    Schematically, the argument can be summarized as follows. 
    Let $ T_{i,j} (E,\hat{\mathbf{m}}) $ be the transmission probability from terminal~$ j $ to terminal~$ i $ at energy~$ E $, measured from the equilibrium Fermi level, and magnetization direction~$ \hat{\mathbf{m}} $.
    Microreversibility implies $ T_{1,2} (E,\hat{\mathbf{m}}) = T_{2,1} (E,-\hat{\mathbf{m}}) $, while current conservation (unitarity) requires $ T_{1,2} = T_{2,1} \equiv T $. 
    Hence, $ T (E,\hat{\mathbf{m}}) = T (E,-\hat{\mathbf{m}}) $ at all energies~$ E $. 
    At zero temperature, the conductance at bias $ V $ is $ G(V) = (e^2/h) \, T(eV) $, with $ e $ denoting the (positive) elementary charge and $ h $ Planck's constant. 
    It follows thus that $ G (V,\hat{\mathbf{m}}) = G (V,-\hat{\mathbf{m}}) $, which is in linear response known as Onsager's reciprocity~\cite{Onsager1931,Onsager1931a}.

\begin{figure}[h!]
        \centering 
        \includegraphics[width=0.45\textwidth]{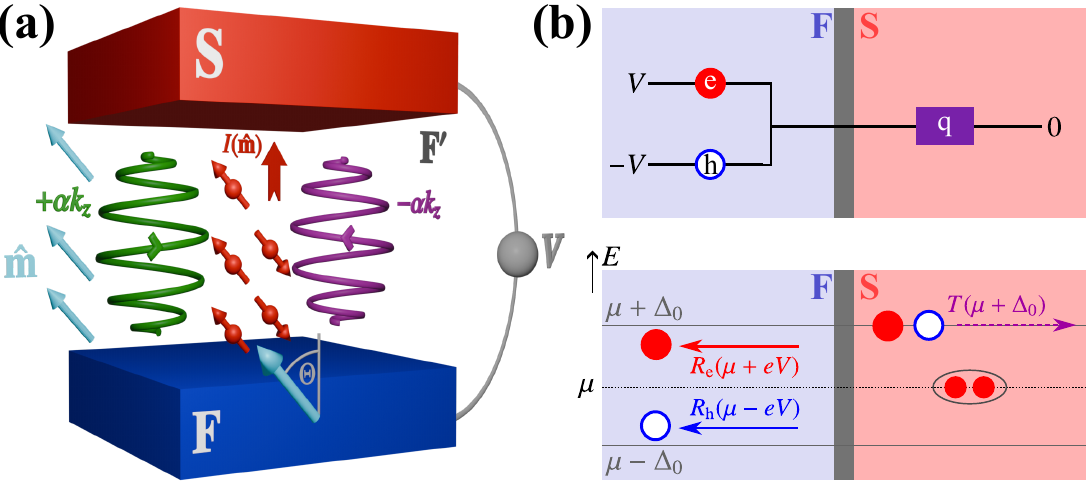}
        \caption{
        (a)~Sketch of the vertical F/F$ ' $/S junction. 
        The magnetization direction~$ \hat{\mathbf{m}} $ in F and F$ ' $ is tilted by the angle $ \Theta $ with respect to the perpendicular $ \hat{z} $-direction~(turquoise). 
        Measuring the spin-polarized tunneling current~$ I({\hat{\mathbf{m}}}) $~(carried by the red electrons with their spins indicated by red arrows) under bias~$ V $ yields the differential conductance $ G(V,\hat{\mathbf{m}}) = \mathrm{d}I(\hat{\mathbf{m}})/\mathrm{d}V $. 
        Chiral SOC in F$ ' $ with the chiral axis parallel to the $ \hat{z} $-transport direction~(the two chiralities are illustrated by right- and left-winding spirals in dark-green and dark-violet color) turns quasiparticle-transmission-dominated transport at $ V \gtrsim \Delta_0 / e $ nonreciprocal under $ \hat{\mathbf{m}} $-reversals, i.e., $ G(V,-\hat{\mathbf{m}}) \neq G(V,\hat{\mathbf{m}}) $. 
        (b)~Top:~Illustration of the three-terminal picture explained in the text, covering scattering between the electron~($ \mathrm{e} $), hole~($ \mathrm{h} $), and quasiparticle~($ \mathrm{q} $) channels at potentials~$ V $, $ -V $, and $ 0 $. Bottom:~Three-terminal picture showing the microscopic details of the scattering processes~[with reflection and transmission probabilities as used in~Eq.~(\ref{eq:BTKconductance})~\cite{Note1}] and the alignment of the involved energy levels with respect to $ \mu $. 
        }
        \label{fig:1}
    \end{figure}

    Microreversibility and unitarity survive when the N terminal is replaced by a superconductor~(S). 
    However, in the Bogoliubov--de Gennes~(BdG) scattering picture, the F terminal splits into effective electron~($ \mathrm{e} $) and hole ($ \mathrm{h} $)~terminals at potentials $ \pm V $, while S provides a third terminal of quasiparticles~($ \mathrm{q} $) at zero potential; see Fig.~\ref{fig:1}. 
    Unitarity no longer enforces equality of Andreev-reflection~(AR) probabilities $ T_\mathrm{h,e} = T_\mathrm{e,h} $; it only requires $ T_\mathrm{h,e} - T_\mathrm{e,h}= T_\mathrm{e,q} - T_\mathrm{q,e} = T_\mathrm{q,h} - T_\mathrm{h,q} $, which is odd in $ \hat{\mathbf{m}} $. Hence, at zero temperature, $ G(V,\hat{\mathbf{m}}) - G(V,-\hat{\mathbf{m}}) = (e^2/h) [T_\mathrm{h,e} (eV) - T_\mathrm{e,h} (eV)] $, which vanishes when the $ \mathrm{q} $-channels are closed or when AR is absent~\footnote{Note that $ T_\mathrm{h,e} $ in the general notation refers to scattering of an incoming electron in F into the hole channel, which is basically the AR process whose probability is denoted as~$ R^\sigma_\mathrm{h} $ in Eq.~(\ref{eq:BTKconductance}), as it is usually done within the Blonder--Tinkham--Klapwijk approach~\cite{Blonder1982}. Analogously, $ T_\mathrm{e,e} $ in the general notation corresponds to specular reflections, indicated by $ R^\sigma_\mathrm{e} $ in Eq.~(\ref{eq:BTKconductance}), while the quasiparticle transmission probability $ T $ covers both $ T_\mathrm{q,e} $ and $ T_\mathrm{q,h} $.}. 
    Particle--hole symmetry makes the asymmetry odd in energy, so the zero-bias conductance stays reciprocal, as Onsager's reciprocity requires. 
    While the $ \mathrm{q} $-channels (nonreciprocity) open at the gap edge in conventional superconductors, the effect can start linearly at zero bias in gapless ones. 
    At large biases, reciprocity is asymptotically restored due to the absence of electron--hole conversion. 
    In normal two-terminal junctions, nonreciprocity energy relaxation can enable nonreciprocity by effectively introducing additional terminals~\cite{Yang2020a}; in superconducting junctions, as we show, it can arise already for elastic scattering once ARs and quasiparticle transmissions coexist. 
    The nonreciprocity is thus ``hidden'' by the nominally two-terminal geometry of the superconducting junction, which conceals an effective three-terminal scattering structure.

    Here, we demonstrate this ``hidden'' nonreciprocity, which we term the \emph{superconducting CISS (SCISS) effect}, in a three-dimensional model junction: a ferromagnetic and a superconducting electrode connected by a magnetized link with chiral spin-orbit coupling~(SOC) that locks the electron spin to its momentum along the chiral axis. 
    The link mimics helical molecules or chiral materials, such as tellurium~\cite{Nakayama2017,Zhu2017,Sakano2020,Calavalle2022} or chiral topological semimetals~\cite{Bradlyn2016,Schroeter2019,Krieger2024}. 
    The SCISS effect vanishes when the magnetization is (anti)parallel or perpendicular to the chiral axis and is maximal at oblique angles, depending on the length of the link. We present the bias and angular dependence of the nonreciprocity, and explain it qualitatively from the energy dispersion of the chiral region.

    \paragraph*{\Sect{Theoretical model.}}
    We consider a ballistic, vertical ferromagnet/ferromagnet$ ' $/superconductor~(F/F$ ' $/S) junction with semi-infinite F~($ z<0 $) and $ s $-wave S~($ z>d $) electrodes separated by a thin link~(F$ ' $; $ 0<z<d $) in which ferromagnetic exchange and chiral SOC (with the chiral axis parallel to the transport direction~$ \hat{z} $) coexist, as illustrated in~Fig.~\ref{fig:1}. 
    We allow for different strengths of the magnetic exchange in F and F$ ' $, whereas the magnetization direction~$ \hat{\mathbf{m}} $ is the same in both regions. 
    While our minimal model serves as a proof of principle for the SCISS effect,
    promising experimental platforms could be based on materials with strong chiral~\cite{Bradlyn2016,Schroeter2019,Sakano2020,MeraAcosta2021,Calavalle2022,Gosalbez2023,Krieger2024} (or radial Rashba~\cite{Bychkov1984,Bychkov1984b,*Bychkov1984c,Menichetti2023,Frank2024,Kang2024,Costa2025,Costa2025a,Naimer2026,Naimer2026arXiv}) SOC with proximity-induced magnetic exchange from F; experiments observed, e.g., chiral SOC with splittings of about $ 0.25 \, \mathrm{eV} $ in trigonal tellurium~\cite{Nakayama2017} and first-principles calculations predicted splittings even beyond $ 1 \, \mathrm{eV} $ for two-dimensional tellurene monolayers~\cite{Zhu2017}.

    Solving the stationary BdG equation~\cite{DeGennes1989}, describing excitations of spin-$ \sigma $ (quasi)particles at energy $ E $~[$ \sigma = (-) 1 $ indicates a spin (anti)parallel to $ \hat{\mathbf{m}} $], 
    \begin{equation}
        \left[ \begin{matrix} \hat{\mathcal{H}}_\mathrm{e} & \hat{\Delta}(z) \\ \hat{\Delta}(z)^\dagger & \hat{\mathcal{H}}_\mathrm{h} \end{matrix} \right] \Psi^\sigma(\mathbf{r}) = E \, \Psi^\sigma(\mathbf{r}) , 
        \label{eq:BdG}
    \end{equation}
    yields the general scattering states for incoming spin-polarized electrons from F in the particle--spin Nambu representation~(see End Matter). 
    The single-particle Hamiltonian for electrons reads as 
    $
        \hat{\mathcal{H}}_\mathrm{e} = \big( -\hbar^2/(2m) \boldsymbol{\nabla}^2 - \mu + V_0 \Theta(z) \Theta(d-z) \big) \hat{\sigma}_0 - \big( \Delta_\mathrm{XC} \, \Theta(-z) + \Delta_\mathrm{XC}' \Theta(z) \Theta(d-z) \big) \left( \hat{\mathbf{m}} \cdot \hat{\boldsymbol{\sigma}} \right) / 2 - \mathrm{i} \alpha \big\{ \hat{\partial}_z , \Theta(z)\Theta(d-z) \big\} \hat{\sigma}_z /2 + V_\mathrm{B} d_\mathrm{B} \big( \delta(z) + \delta(z-d) \big)
    $
    and its time-reversed counterpart for holes is $ \hat{\mathcal{H}}_\mathrm{h} = -\hat{\sigma}_y \hat{\mathcal{H}}_\mathrm{e}^* \hat{\sigma}_y $. 
    Thereby, $ \hat{\sigma_0} $~($ \hat{\sigma}_i $) indicates the $ 2 \times 2 $ identity ($ i $th Pauli matrix) entering $ \hat{\boldsymbol{\sigma}} = [ \hat{\sigma}_x , \hat{\sigma}_y , \hat{\sigma}_z ]^\top $, $ \Delta_\mathrm{XC} $~($ \Delta_\mathrm{XC}' $) is the magnetic exchange splitting in F~(F$ ' $) with magnetization direction $ \hat{\mathbf{m}} = [ \sin(\Theta) \cos(\Phi) , \sin(\Theta) \sin(\Phi) , \cos(\Theta) ]^\top $, and $ m $~($ \mu $) corresponds to the quasiparticle mass~(chemical potential), which is taken to be the same in all junction regions; $ \Theta(z) $ refers to the Heaviside step function. 
    At the F/F$ ' $ and F$ ' $/S interfaces, we include thin tunneling barriers that have the same transparency and are modeled in a deltalike way with heights~$ V_\mathrm{B} $ and widths~$ d_\mathrm{B} $, while the chiral SOC inside F$ ' $ is parameterized by $ \alpha $ and its Hamiltonian was symmetrized with the anticommutator~$ \big\{ \hat{k}_z , \Theta(z) \Theta(d-z) \big\} $ to make it Hermitian~\cite{Meijer2002}; $ V_0 $ is the tunneling potential in F$ ' $. 
    We approximate the real-valued superconducting pairing as $ \hat{\Delta} (z) = \Delta_0 \, \Theta(z) \, \hat{\sigma}_0 $~\cite{Beenakker1997}, where $ \Delta_0 $ indicates the isotropic $s$-wave superconducting gap at zero temperature.

    After obtaining the scattering states~$ \Psi^\sigma(\mathbf{r}) $ and determining the total probabilities of the incoming electrons undergoing specular reflections, $ R_\mathrm{e}^\sigma (E) $, and ARs, $ R_\mathrm{h}^\sigma (E) $, we numerically evaluate the zero-temperature differential conductance~$ G = G(V) $ from the Blonder--Tinkham--Klapwijk formula~\cite{Blonder1982}  
    \begin{equation}
        G = G_0 \sum_{\sigma = \pm 1} \int_0^{k_\mathrm{e,max}^\sigma} \mathrm{d} k_\parallel \, k_\parallel \left[ 1- R_\mathrm{e}^\sigma(eV) + R_\mathrm{h}^\sigma(-eV) \right] / k_\mathrm{F}^2 , 
        \label{eq:BTKconductance}
    \end{equation}
    where $ k_\parallel = |\mathbf{k}_\parallel| $ is the amplitude of the in-plane wave vector $ \mathbf{k}_\parallel = [k_x , k_y , 0]^\top $~(parallel to the junction interfaces) and $ G_0 = Ae^2 k_\mathrm{F}^2 / (2\pi h) $ corresponds to Sharvin's conductance of a perfectly transparent point contact with cross-section area $ A $~($ k_\mathrm{F} = \sqrt{2m\mu}/\hbar $ is the Fermi wave vector); see End Matter for details. 
    The spin-dependent cut-off $ k_{\mathrm{e,max}}^\sigma = k_\mathrm{F} \sqrt{1 + E/\mu + \sigma P} $ in the $ k_\parallel $-integration over all transverse channels ensures that only propagating incoming states contribute~[$ P(') = \Delta_\mathrm{XC}^{(')}/(2\mu) $ is the F($ ' $) spin polarization].

    \paragraph*{\Sect{Rationale.}}

        \begin{figure*}
        \centering
        \includegraphics[width=\textwidth]{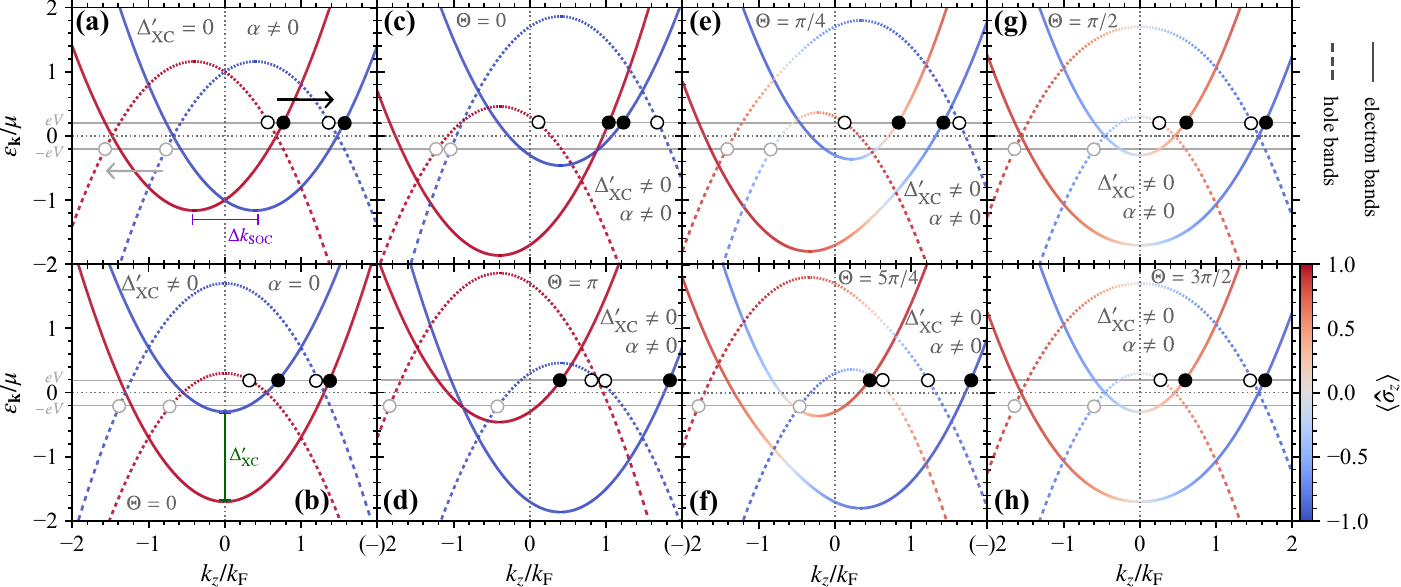}
        \caption{Calculated dispersions~$ \varepsilon_\mathbf{k} (k_z) $---measured with respect to the chemical potential $ \mu $---of the electron~(solid) and hole~(dashed) bands in the F$ ' $ tunneling region; $ k_z $ indicates the momentum along the tunneling direction and the color coding illustrates the $ \hat{\sigma}_z $-spin contents. 
        (a)~If F$ ' $ is nonmagnetic, the chiral SOC splits the bands by $ \Delta k_\mathrm{SOC} = \alpha k_\mathrm{F}^2 / \mu $ in momentum~[cf. Eqs.~(\ref{eq:WVFPrime1})--(\ref{eq:WVFPrime2})], while finite ferromagnetic exchange in the absence of SOC splits the bands in energy and opens the gap $ \Delta_\mathrm{XC}' $~(b). 
        (c)--(d)~Magnetic exchange with a magnetization (anti)parallel to the chiral axis~[$ \Theta = (\pi) \, 0 $] and SOC shift the spin-split bands in both momentum and energy. 
        (e)--(f)~Tilting the magnetization~(e.g., $ \Theta = \pi/4 $, $ 5\pi/4 $) skews the electron~(hole) bands around their minima~(maxima) and induces an asymmetric mixing of their spin contents. 
        (g)--(h)~Magnetizations aligned perpendicular to the chiral axis~($ \Theta = \pi/2 $, $ 3\pi/2 $) lead to an exchange splitting of the bands, accompanied by a spin mixing due to spin precessions. 
        The black full~(empty) circles indicate right-propagating incoming or transmitted electrons~(holes), the gray empty circles refer to the left-propagating Andreev-reflected holes. 
        Note that AR always involves an electron and hole at opposite $ k_z $ and energy, suggesting that the AR probabilities are reciprocal under reversing $ \hat{\mathbf{m}} $ due to $ \varepsilon_\mathbf{k} (k_z , \hat{\mathbf{m}}) = \varepsilon_\mathbf{k} (-k_z , -\hat{\mathbf{m}}) $. 
        Transmissions of quasiparticles at low energies are subject to the band skewness of the bands at tilted magnetization, resulting in the SCISS nonreciprocity. 
        Parameters are~(if not otherwise indicated) $ \Delta_\mathrm{XC}' = 1.4\mu $~($ P'=0.7 $), $ \alpha k_\mathrm{F} = 0.8 \mu $, $ \mathbf{k}_\parallel = \mathbf{0} $~(normal incidence), and $ \Phi = 0 $. 
        }
        \label{fig:2} 
    \end{figure*}

    Figure~\ref{fig:2} illustrates the spin-resolved dispersions of the electron and hole tunneling states in the chiral F$ ' $ region, $ \varepsilon_\mathbf{k} $, as a function of the momentum $ k_z $ along the transport direction, obtained from a numerical diagonalization of the BdG Hamiltonian in~Eq.~\eqref{eq:BdG}. 
    For vanishing ferromagnetic exchange, SOC splits the initially doubly spin-degenerate parabolic electron and hole bands by $ \Delta k_\mathrm{SOC} $ in momentum~[Fig.~\ref{fig:2}(a)], whereas finite magnetic exchange in the absence of SOC spin-splits the bands in energy and opens the exchange gap~$ \Delta_\mathrm{XC}' $ between majority and minority bands~[Fig.~\ref{fig:2}(b)]. 

    Most interesting is the interplay of both magnetic exchange and SOC, which is shown for out-of-plane $ \hat{\mathbf{m}} $-angles~$ \Theta = 0 $, $ \pi/4 $, $ \pi/2 $, and the reversed magnetization directions~$ -\hat{\mathbf{m}} $ given by $ \Theta \to \pi + \Theta $~(as the in-plane angle is $ \Phi=0 $~\footnote{Note that the chiral SOC term $ \propto \hat{k}_z \hat{\sigma}_z $ in the BdG Hamiltonian, Eq.~(\ref{eq:BdG}), does not couple spin to the in-plane momentum $ \mathbf{k}_\parallel = [k_x , k_y , 0]^\top $. The conductance is therefore invariant under rotations of the in-plane magnetization angle~$ \Phi $. Consequently, reversing the magnetization direction~$ \hat{\mathbf{m}} $ given by the angles $ (\Theta , \Phi=0) $ can be done through going to either $ (\pi + \Theta , \Phi=0 ) $ or equivalently $ (\pi - \Theta , \pi + \Phi) $.}), in~Figs.~\ref{fig:2}(c)--\ref{fig:2}(h). 
    If the magnetization is aligned parallel to the chiral axis~($ \Theta = 0 $), the bands reflect the combination of both the above-discussed momentum and energy shifts, while still remaining parabolic in $ k_z $. 
    As the magnetic and SOC parts in the BdG Hamiltonian~[Eq.~\eqref{eq:BdG}] commute in this case, the bands have pure up and down $ \hat{\sigma}_z $-spin contents. 
    Reversing the magnetization direction~($ \Theta=\pi $) flips the band structure along the energy axis, $ \varepsilon_\mathbf{k} (k_z , \hat{\mathbf{m}}) = \varepsilon_\mathbf{k} (-k_z , -\hat{\mathbf{m}}) $, as imposed by time-reversal symmetry~(TRS)~[cf. Figs.~\ref{fig:2}(c)--\ref{fig:2}(d)]; note that also the spin contents of the bands are flipped due to exchanging majority and minority bands under $ \hat{\mathbf{m}} \to -\hat{\mathbf{m}} $. 

    Aligning $ \hat{\mathbf{m}} $ perpendicular to the chiral axis~($ \Theta = \pi/2 $) decouples the band-structure effects of magnetic exchange and SOC. 
    The magnetic exchange opens the exchange gap~$ \Delta_\mathrm{XC}' $, while the precession of the spin along the chiral axis equally mixes the spin contents. 
    The parabolic bands are symmetric around $ k_z=0 $, implying again $ \varepsilon_\mathbf{k} (k_z , \hat{\mathbf{m}}) = \varepsilon_\mathbf{k} (-k_z , -\hat{\mathbf{m}}) $ under a reversal of $ \hat{\mathbf{m}} $~($ \Theta = 3\pi/2 $). 
    As the spin mixing is induced by spin precessions along $ \hat{z} $ and the magnetizations are fully orthogonal to $ \hat{z} $, the spins precess on average by the same angles at $ \hat{\mathbf{m}} $ and $ -\hat{\mathbf{m}} $, and the spin contents of the bands are the same in both cases~[cf. Figs.~\ref{fig:2}(g)--\ref{fig:2}(h)]. 

    Finally, we consider a tilted magnetization ($ \Theta = \pi/4 $). 
    As shown in Figs.~\ref{fig:2}(e)--\ref{fig:2}(f), the coupling of the SOC to the tilted magnetization produces higher-order (cubic) momentum terms in the dispersion such that the electron~(hole) bands are skewed around their energy minima~(maxima) and lose their parabolic character at low energies, while the $ \hat{\sigma}_z $-spin contents of the bands are anisotropically mixed due to the noncollinearity of the magnetization and chiral axis. 
    Under magnetization reversals~($ \Theta = 5\pi/4 $), the bands still obey $ \varepsilon_\mathbf{k} (k_z , \hat{\mathbf{m}}) = \varepsilon_\mathbf{k} (-k_z , -\hat{\mathbf{m}}) $ with additionally flipped spins. 

    Let us now discuss the transport ramifications of these band-structure characteristics. 
    In the subgap regime at $ eV < \Delta_0 $, the junction is effectively a two-terminal device whose conductance is reciprocal under reversals of the TRS-breaking terms in the BdG Hamiltonian~($ \hat{\mathbf{m}} $ in our case). 
    The two terminals refer to electron specular reflections at bias $ eV $ with probability $ R_\mathrm{e}^\sigma (eV) $ and hole-involving ARs at $ -eV $ with probability $ R_\mathrm{h}^\sigma (-eV) $.     
    Using $ R_\mathrm{e}^\sigma (eV) + R_\mathrm{h}^\sigma (eV) = 1 $, we rewrite the conductance at magnetization~$ \hat{\mathbf{m}} $~[recall Eq.~\eqref{eq:BTKconductance}] as $ G (V,\hat{\mathbf{m}}) \propto \sum_\sigma \int \mathrm{d} k_\parallel \, k_\parallel \big[ R_\mathrm{h}^\sigma (eV , \hat{\mathbf{m}}) + R_\mathrm{h}^\sigma (-eV , \hat{\mathbf{m}}) \big] $. 
    The change of the conductance under a $ \hat{\mathbf{m}} $-reversal is therefore given by $ \Delta G (V) := G (V,-\hat{\mathbf{m}}) - G (V,\hat{\mathbf{m}}) \propto \sum_\sigma \int \mathrm{d}k_\parallel \, \big\{ \big[ R_\mathrm{h}^\sigma (eV , -\hat{\mathbf{m}}) - R_\mathrm{h}^\sigma (eV, \hat{\mathbf{m}}) \big] + \big[ R_\mathrm{h}^\sigma (-eV , -\hat{\mathbf{m}}) - R_\mathrm{h}^\sigma (-eV, \hat{\mathbf{m}}) \big] \big\} = 0 $. 
    Due to the TRS symmetry of the bands, $ \varepsilon_\mathbf{k} (k_z , \hat{\mathbf{m}}) = \varepsilon_\mathbf{k} (-k_z , -\hat{\mathbf{m}}) $, the AR probabilities are always pairwise equal and the subgap conductance is always reciprocal under $ \hat{\mathbf{m}} $-reversals.

    At bias voltages $ eV \gg \Delta_0 $, we recover the normal-conducting two-terminal F/F$ ' $/N junction~(ARs are suppressed), and the conductance is reciprocal under $ \hat{\mathbf{m}} $-reversals. 
    In the band-structure picture presented in~Fig.~\ref{fig:2}, the N regime is re-established at $ \varepsilon_\mathbf{k} \gg \mu $, where even the bands for tilted magnetizations restore their parabolic momentum dependence such that the group velocities of the involved reflected and transmitted electrons are pairwise equal under $ \hat{\mathbf{m}} $-reversals and will carry the same amount of current.

    The skewness of the bands for tilted magnetizations is thus expected to affect transport only when the bias just overcomes $ \Delta_0 $, as the quasiparticle channel opens. 
    The coexistence of quasiparticle transmissions at energies around $ \Delta_0 $ with the specular and ARs turns the junction into a three-terminal device.  
    Scrutinizing the transmission states in~Figs.~\ref{fig:2}(e)--\ref{fig:2}(f) suggests that the group velocities, and thereby the carried currents, of the quasiparticle tunneling states are indeed no longer equal at magnetizations $ \hat{\mathbf{m}} $ and $ -\hat{\mathbf{m}} $. 
    As a result, the chiral SOC imprints a ``hidden'' magnetization nonreciprocity on the tunneling conductance~(i.e., $ \Delta G \neq 0 $), which is the SCISS effect that we  quantify by the SCISS coefficient $ \gamma_\mathrm{S} (V) := \Delta G(V)/G_0 = \big( G (V , -\hat{\mathbf{m}}) - G (V , \hat{\mathbf{m}}) \big)/G_0 $. 
    We expect the largest nonreciprocity when the transmitted quasiparticles have maximal electron and hole contents~[which depend nonlinearly on bias through the BCS coherence factors in~Eq.~\eqref{eq:CoherenceFactors}] close to $ \Delta_0 $ such that coupling the skewed electron and hole bands maximizes the asymmetry, while the SCISS effect has to vanish in both the subgap region~($ eV < \Delta_0 $) and normal-state limit~($ eV \gg \Delta_0 $). 
    The effect relies therefore crucially on the low-energy skewness of the bands in the tunneling region that the chiral SOC induces when the magnetization is tilted. 
    If one of these ingredients is missing~[e.g., for magnetizations (anti)parallel~($ \Theta = \pi $, $ 0 $) or perpendicular~($ \Theta = \pi/2 $, $ 3\pi /2 $) to the chiral axis], the bands are fully parabolic and the SCISS effect disappears.

    \paragraph*{\Sect{Numerical results.}}

    \begin{figure}
        \centering
        \includegraphics[width=0.45\textwidth]{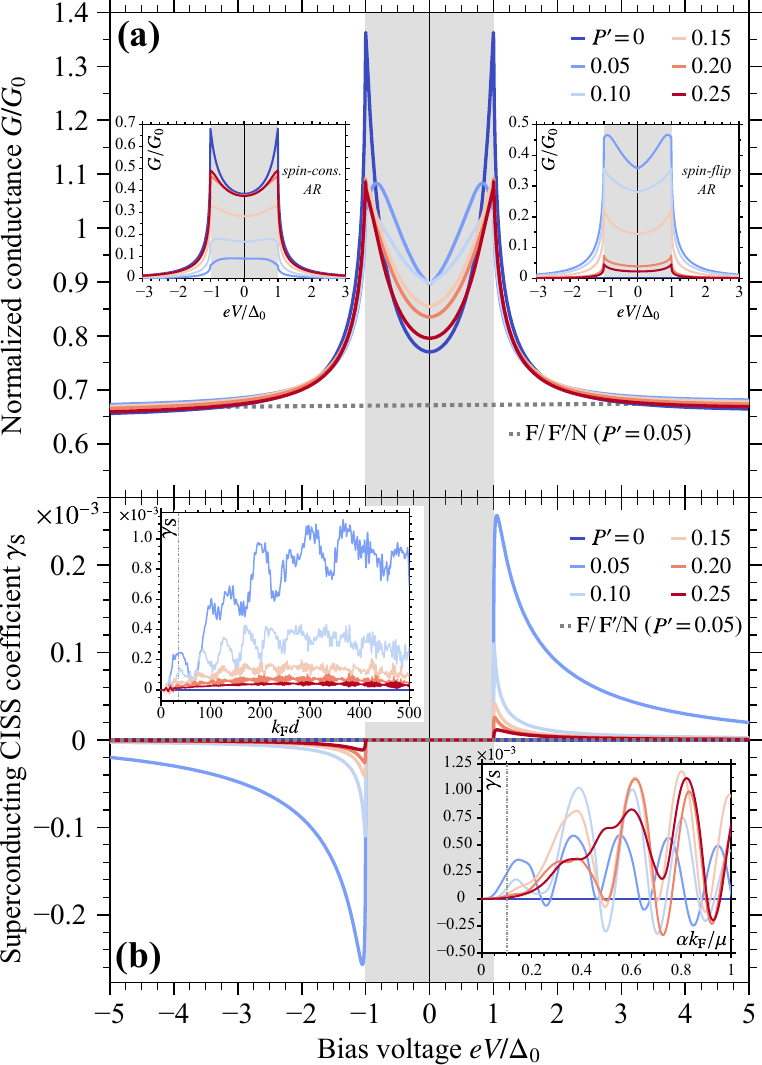}
        \caption{(a)~Calculated conductance spectra~$ G(V) $ for different indicated F$ ' $ spin polarizations~$ P' $ and tilted magnetization direction $ \Theta = \pi / 4 $. 
        The insets show the conductance contributions of spin-conserving and spin-flip ARs. 
        For comparison, the gray dashed line refers to a normal-state F/F$ ' $/N junction with $ P'=0.05 $. 
        (b)~Calculated SCISS coefficients~$ \gamma_\mathrm{S} (V) = \big( G(V,-\hat{\mathbf{m}}) - G(V,\hat{\mathbf{m}}) \big) / G_0 $ vs bias~$ V $ for the same F$ ' $ spin polarizations and tilted magnetization as in~(a). 
        Other parameters are $ P = 0.25 $, $ k_\mathrm{F} d = 32 $, $ \alpha k_\mathrm{F} = 0.1\mu $, $ Z=0.25 $, and $ V_0 = 0 $. 
        The insets illustrate the dependence of $ \gamma_\mathrm{S} (V = 1.02\Delta_0/e) $ on the dimensionless F$ ' $ length~$ k_\mathrm{F} d $~(top left) and SOC splitting~$ \alpha k_\mathrm{F} $~(bottom right); the dot-dashed lines indicate $ k_\mathrm{F}d = 32 $ and $ \alpha k_\mathrm{F} = 0.1 $.  } 
        \label{fig:3} 
    \end{figure}

    In Fig.~\ref{fig:3}, we present the numerically computed conductance spectra~$ G(V) $ and SCISS coefficients~$ \gamma_\mathrm{S}(V) $ for a F/F$ ' $/S junction with the weak F spin polarization~$ P=0.25 $, realistic SOC splitting~$ \alpha k_\mathrm{F} = 0.1\mu $, magnetization direction~$ \hat{\mathbf{m}} $ tilted by $ \Theta = \pi/4 $~($ \Phi=0 $), and weak interfacial barriers~$ Z = m V_\mathrm{B} d_\mathrm{B} / (\hbar^2 k_\mathrm{F}) = 0.25 $~[interfacial transparency $ \tau = 1/(1+Z^2) \approx 0.94 $]. 
    We assume $ \Delta_0 = 1 \, \mathrm{meV} = 10^{-3} \mu $, while the spin polarization in the F$ ' $ link, whose length is $ d = 32/k_\mathrm{F} $~($ d \approx 4 \, \mathrm{nm} $ for iron with $ k_\mathrm{F} \approx 8 \times 10^9 \, \mathrm{m}^{-1} $~\cite{Martinez2020}) is increased from $ P'=0 $ to $ P'=0.25 = P $. 

    In the subgap regime~($ eV < \Delta_0 $), tuning the mismatch between the spin-split bands in F and F$ ' $~(by changing the ratio between $ P $ and $ P' $) controls the interplay between spin-conserving (singlet) and spin-flip (triplet) ARs~\cite{Bergeret2005}. 
    Spin-conserving ARs are most likely to happen when F$ ' $ is nonmagnetic~($ P' = 0 $), whereas a large band mismatch~(e.g., $ P' = 0.05 $ and $ P=0.25 $) results in a strong suppression of spin-conserving ARs~(electrons that could be Andreev reflected at the F$ ' $/S interface will not find a minority-spin partner to go back into F) and simultaneously a significant enhancement of spin-flip ARs. 
    Further increasing $ P' $ reduces the band mismatch, explaining that spin-conserving ARs dominate again as $ P' \to P $. 
    Due to the large spin-flip AR contribution, the zero-bias conductance is maximal at $ P'=0.05 $ and monotonically reduced with larger $ P' $. 
    Note that also the supergap conductance at $ eV > \Delta_0 $ reflects the non-monotonic dependence of spin-flip scatterings~(including spin-flip quasiparticle transmissions) on $ P' $, reaching its maximal amplitudes likewise at strong band mismatch, $ P'=0.05 $~[though the variations are generally much smaller than for ARs in the subgap region, suggesting that the SCISS effect will be much smaller than the magnetoanisotropic AR~\cite{Hoegl2015,*Hoegl2015a,Amundsen2024}, which we analyze in the Supplemental~Material~(SM)~\footnote{See the attached Supplemental~Material, including Refs.~\cite{Martinez2020,Bozovic2002,*Bozovic2005,Costa2021,Baumgartner2022a,Costa2023,Hoegl2015,*Hoegl2015a,Zutic1999,Zutic2000,*Zutic2000alt,Nakayama2017,Soulen1998}, for details.}]. 
    For comparison, we included the conductance of the normal-state F/F$ ' $/N junction at $ P'=0.05 $ as a dashed curve in~Fig.~\ref{fig:3}, representing the Ohmic regime with a linear $ I $--$ V $-characteristics. 

    The SCISS effect vanishes when the junction acts as a two-terminal device, i.e., at AR-dominated subgap voltages~($ eV < \Delta_0 $), in the normal-state limit~($ eV \gg \Delta_0 $), and therefore also for the F/F$ ' $/N junction. 
    However, at $ eV \gtrsim \Delta_0 $, quasiparticle transmissions become possible and the junction behaves as a three-terminal device: the transmitted particles are exposed to the skewed and anisotropically spin-mixed low-energy states in the F$ ' $ region and the conductance becomes nonreciprocal under $ \hat{\mathbf{m}} $-reversals. 
    The SCISS coefficient~$ \gamma_\mathrm{S} $ is largest in amplitude~(around $ 2.5 \times 10^{-4} $ here) at energies close to~$ \Delta_0 $ due to the mixing of equally large electron and hole quasiparticle contents~(as explained before) and when the anisotropic spin-mixing of the F$ ' $ bands also produces the largest spin-flip transmissions~(at $ P'=0.05 $ here); suppressed spin-flip scatterings at larger $ P' $ strongly reduce $ \gamma_\mathrm{S} $. 
    Note that $ \gamma_\mathrm{S} $ is odd in bias, reflecting that the skewness of the bands at $ \hat{\mathbf{m}} $ and $ -\hat{\mathbf{m}} $ is reversed when going from positive to negative momentum~[cf. Figs.~\ref{fig:2}(e) and \ref{fig:2}(f)].

    Owing to the deltalike barriers at the F/F$ ' $ and F$ ' $/S interfaces, the charge carriers can traverse the F$ ' $ link multiple times before being transmitted into S; constructive~(destructive) interference of right- and left-propagating states can thus boost~(suppress) the nonreciprocity, suggesting that $ \gamma_\mathrm{S} $ strongly oscillates~(including possible sign reversals) as a function of the SOC strength $ \alpha $, F$ ' $ length $ d $, and spin polarization~$ P' $~(usually referred to as \emph{geometrical oscillations}~\cite{Bozovic2002,*Bozovic2005,Costa2021}). 
    The insets of Fig.~\ref{fig:3} show the strongly oscillatory dependence of $ \gamma_\mathrm{S}(V = 1.02\Delta_0 / e) $ on $ d $ and $ \alpha $, from which we deduce that the maximal nonreciprocity can reach amplitudes of around~$ \Delta G \sim 1.3 \times 10^{-3} G_0 $~(which corresponds to about $ 1 \, \% $ of the total tunneling conductance) for the model parameters. 
    We also verify in the SM~\cite{Note3} that reversing the chirality of F$ ' $~(i.e., reversing the sign of $ \alpha $) reverses the sign of $ \gamma_\mathrm{S} $, similar to a reversal of $ \hat{\mathbf{m}} $.

    \begin{figure}
        \centering
        \includegraphics[width=0.45\textwidth]{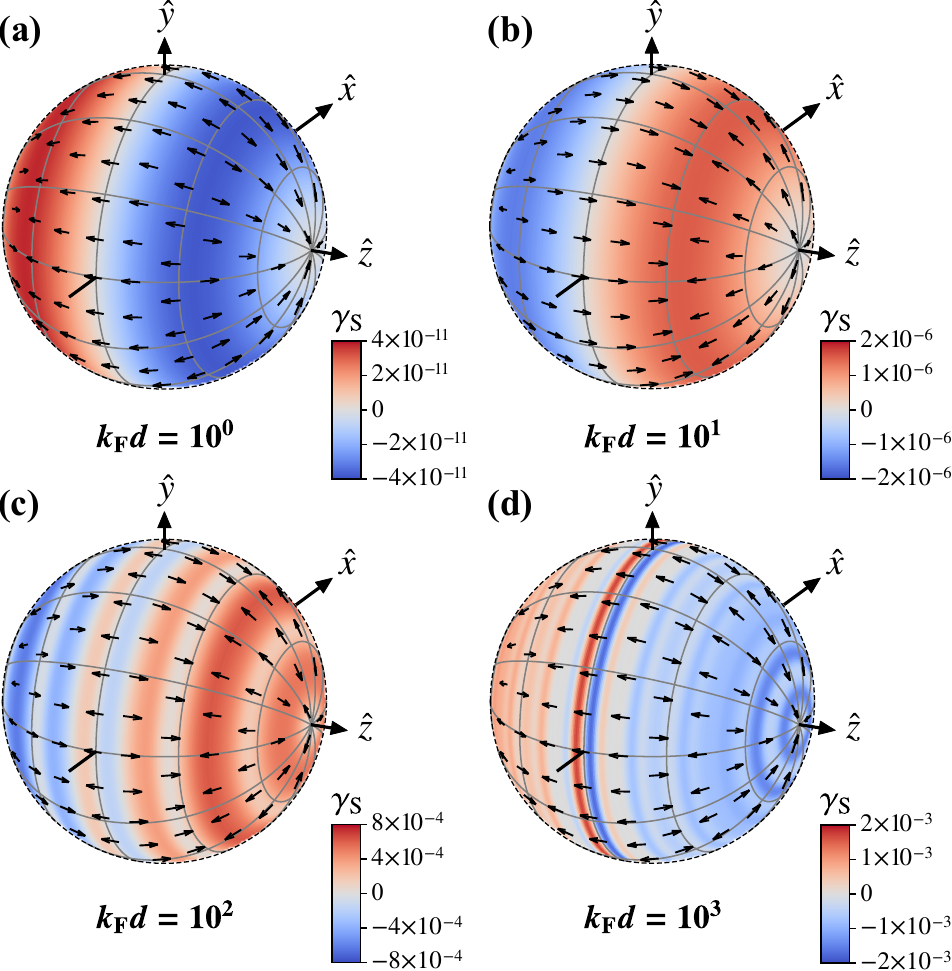}
        \caption{Calculated angular dependencies of the SCISS coefficient~$ \gamma_\mathrm{S} (V = 1.02\Delta_0/e) $ on the magnetization direction for different F$ ' $ lengths~$ d $ and spin polarization $ P' = 0.05 $: (a)~$ d = 1/k_\mathrm{F} $, (b)~$ d = 10 / k_\mathrm{F} $, (c)~$ d = 100 / k_\mathrm{F} $, and (d)~$ d = 1000 / k_\mathrm{F} $. Black arrows indicate the gradient profile; other parameters as in~Fig.~\ref{fig:3}. } 
        \label{fig:4} 
    \end{figure}

    The geometrical oscillations of $ \gamma_\mathrm{S}(V = 1.02\Delta_0 / e) $ as a function of $ d $ are again visible in~Fig.~\ref{fig:4}, which illustrates the full angular dependence of $ \gamma_\mathrm{S} $ on the magnetization direction for different $ k_\mathrm{F} d $, covering F$ ' $ lengths over four orders of magnitude and thereby enhancing $ \gamma_\mathrm{S} $ from values of $ 10^{-11} $ for atomically thin chiral links~($ k_\mathrm{F} d = 10^0 $) to $ 10^{-3} $ for links with a length of $ 100 \, \mathrm{nm} $ and beyond~($ k_\mathrm{F} d = 10^3 $).  
    Since the SCISS vanishes for both collinear and perpendicular chiral ($\hat{\mathbf{n}}= \hat{\mathbf{e}}_z$) and magnetization ($\hat{\mathbf{m}}$) vectors, the lowest-order angular dependence of $ \gamma_\mathrm{S} $, exhibited by short links 
    $ k_\mathrm{F} d \lesssim 10^1 $, is described by $\gamma_\mathrm{S} \propto ( \hat{\mathbf{n}} \cdot \hat{\mathbf{m}} ) \big[ 1 - ( \hat{\mathbf{n}} \cdot \hat{\mathbf{m}} )^2 \big] = \cos(\Theta) \sin^2(\Theta) $; $ \gamma_\mathrm{S} $ is therefore maximal at the cube diagonal angle~$ \Theta_0 = \arccos(1/\sqrt{3}) \approx 54.7^\circ $. 
    At larger $ k_\mathrm{F} d $, interfering right- and left-propagating waves in F$ ' $ imprint geometrical oscillations also on the $ \Theta $-dependence and produce a complicated angular modulation of $ \gamma_\mathrm{S} $ including higher-harmonic terms in the above expansion. 
    In the SM~\cite{Note3}, we analyze the geometrical oscillations of $ \gamma_\mathrm{S} $ further and demonstrate that the SCISS effect is robust against moderate mismatch of Fermi wave vectors~(chemical potentials) between the electrodes and the F$ ' $ tunneling region~\cite{Zutic1999,Zutic2000,*Zutic2000alt}, mimicked by including a finite $ V_0 $ tunneling potential~(so far, $ V_0=0 $). 
    We also note that the SCISS effect at magnetizations (anti)parallel to $ \hat{\mathbf{n}} $~[$ \Theta = (\pi) \, 0 $] vanishes due to the linearity of the SOC, which can be gauged away using~$ \Psi^\sigma (\mathbf{r}) \mapsto \mathrm{e}^{-\mathrm{i} \sigma m \alpha z / \hbar^2} \, \Psi^\sigma (\mathbf{r})  $~\cite{Aleiner2001,*Aleiner2001Erratum,Stano2005}; linear SOC thus requires  an oblique magnetization to mimic a magnetic spiral~\cite{Bergeret2001a,Volkov2003,Houzet2007,Braunecker2010,Kulagina2014,Silaev2017,Spuri2024,Nikolic2025} and exhibit the SCISS effect. 
    The gauge argument no longer holds for three-dimensional Weyl-like SOC~$ \mathbf{k} \cdot\hat{\boldsymbol{\sigma}} $ or SOC with higher-order momentum terms, and the SCISS effect could then occur even for (anti)parallel magnetizations.

    \paragraph*{\Sect{Conclusions.}}
    In summary, we proposed a set-up to induce the SCISS effect in superconducting magnetic tunnel junctions. 
    The competition of chiral (or radial Rashba) SOC with a tilted magnetization inside the tunneling region imprints an anisotropic skewness on the low-energy dispersion of electrons and holes. 
    While this skewness does not impact the AR-dominated subgap regime~(as ARs always involve electron and counter-propagating hole states simultaneously), it turns the conductance near the superconducting gap nonreciprocal under reversals of the magnetization direction when specular reflections, ARs, and quasiparticle transmissions coexist. 
    We analyzed the skewness of the band structure and its connections with the SCISS effect from numerical calculations for realistic junction parameters, and demonstrated a wide tunability of the effect over orders of magnitude. 
    Our results provide an important contribution to unravel a ``hidden'' chirality-induced spin selectivity in superconducting systems.

    \begin{acknowledgments}
        The authors acknowledge the use of Claude~(Sonnet 5.5) for assistance with C++ code development for the numerical calculation of the conductance and the critical assessment of theoretical arguments. 
        The authors directed the use of AI, critically evaluated its suggestions, and independently verified the analytical and numerical results. The authors take full responsibility for the scientific content and conclusions of this work. 
        This work was funded by Deutsche Forschungsgemeinschaft (DFG, German Research Foundation)---Project-IDs 454646522; 314695032---and by DFG under Germany's Excellence Strategy---EXC 3112---Project ID 533767171.  
    \end{acknowledgments}

    \newpage

    \section*{END MATTER}

    \paragraph*{\Sect{Model details.}}
    To compute the conductance of the junction by means of~Eq.~\eqref{eq:BTKconductance}, we solve the BdG equation~[cf. Eq.~\eqref{eq:BdG}] in the different regions of the junction to obtain the scattering states $ \Psi^\sigma(\mathbf{r}) $ for incoming spin-$ \sigma $ electrons from the F region [$ \sigma = (-) 1 $ indicates a spin (anti)parallel to $ \hat{\mathbf{m}} $]. 
    Due to the translational invariance of the BdG Hamiltonian in the plane parallel to the interfaces~(i.e., $ \mathbf{k}_\parallel = [k_x , k_y , 0]^\top $ does not couple to spin), we factorize the scattering states into $ \Psi^\sigma(\mathbf{r}) = \psi^\sigma(z) \, \mathrm{e}^{\mathrm{i} (\mathbf{k}_\parallel \cdot \mathbf{r}_\parallel )} $ with $ \mathbf{r}_\parallel = [x , y , 0]^\top $. 
    Substituting the factorized ansatz for $ \Psi^\sigma(\mathbf{r}) $ into Eq.~\eqref{eq:BdG} results in an effectively reduced one-dimensional scattering problem for the unknown $ \psi^\sigma(z) $, from which we finally obtain 
    \begin{multline}
        \psi^\sigma(z<0) = \mathrm{e}^{\mathrm{i} k_\mathrm{e}^\sigma z} \chi_\mathrm{e}^\sigma 
        + r_\mathrm{e}^{\sigma,\sigma} \mathrm{e}^{-\mathrm{i} k_\mathrm{e}^\sigma z} \chi_\mathrm{e}^\sigma 
        + r_\mathrm{e}^{\sigma,-\sigma} \mathrm{e}^{-\mathrm{i} k_\mathrm{e}^{-\sigma} z} \chi_\mathrm{e}^{-\sigma} 
        \\ 
        + r_\mathrm{h}^{\sigma,-\sigma} \mathrm{e}^{\mathrm{i} k_\mathrm{h}^{-\sigma} z} \chi_\mathrm{h}^{-\sigma}
        + r_\mathrm{h}^{\sigma,\sigma} \mathrm{e}^{\mathrm{i} k_\mathrm{h}^{\sigma} z} \chi_\mathrm{h}^{\sigma}
        \label{eq:StatesF}
    \end{multline}
    in the F region,   
    \begin{multline}
        \psi^\sigma(0<z<d) = \varepsilon_+^{\sigma,\Uparrow} \mathrm{e}^{\mathrm{i} p_{\mathrm{e},+}^\Uparrow z} \phi(p_{\mathrm{e},+}^\Uparrow) 
            + \varepsilon_-^{\sigma,\Uparrow} \mathrm{e}^{\mathrm{i} p_{\mathrm{e},-}^\Uparrow z} \phi(p_{\mathrm{e},-}^\Uparrow) \\ 
            + \varepsilon_+^{\sigma,\Downarrow} \mathrm{e}^{\mathrm{i} p_{\mathrm{e},+}^\Downarrow z} \phi(p_{\mathrm{e},+}^\Downarrow) 
            + \varepsilon_-^{\sigma,\Downarrow} \mathrm{e}^{\mathrm{i} p_{\mathrm{e},-}^\Downarrow z} \phi(p_{\mathrm{e},-}^\Downarrow) \\
            +\eta_+^{\sigma,\Uparrow} \mathrm{e}^{\mathrm{i} p_{\mathrm{h},+}^\Uparrow z} \phi(p_{\mathrm{h},+}^\Uparrow) 
            + \eta_-^{\sigma,\Uparrow} \mathrm{e}^{\mathrm{i} p_{\mathrm{h},-}^\Uparrow z} \phi(p_{\mathrm{h},-}^\Uparrow) \\ 
            + \eta_+^{\sigma,\Downarrow} \mathrm{e}^{\mathrm{i} p_{\mathrm{h},+}^\Downarrow z} \phi(p_{\mathrm{h},+}^\Downarrow) 
            + \eta_-^{\sigma,\Downarrow} \mathrm{e}^{\mathrm{i} p_{\mathrm{h},-}^\Downarrow z} \phi(p_{\mathrm{h},-}^\Downarrow) 
            \label{eq:StatesFPrime}
    \end{multline} 
    in the F$ ' $ region, as well as 
    \begin{multline}
        \psi^\sigma(z>d) = t_\mathrm{e}^{\sigma,\sigma} \mathrm{e}^{\mathrm{i} q_\mathrm{e} z} \left[ \begin{matrix} u \\ 0 \\ v \\ 0 \end{matrix} \right] 
        + t_\mathrm{e}^{\sigma,-\sigma} \mathrm{e}^{\mathrm{i} q_\mathrm{e} z} \left[ \begin{matrix} 0 \\ u \\ 0 \\ v \end{matrix} \right] \\ 
        + t_\mathrm{h}^{\sigma,\sigma} \mathrm{e}^{-\mathrm{i} q_\mathrm{h} z} \left[ \begin{matrix} v \\ 0 \\ u \\ 0 \end{matrix} \right] 
        + t_\mathrm{h}^{\sigma,-\sigma} \mathrm{e}^{-\mathrm{i} q_\mathrm{h} z} \left[ \begin{matrix} 0 \\ v \\ 0 \\ u \end{matrix} \right] 
        \label{eq:StatesS}
    \end{multline} 
    in the S region. 
    
    The electron~(hole) wave vectors in F are given by 
    \begin{equation}
        k_\mathrm{e \, (h)}^\sigma = k_\mathrm{F} \sqrt{1 + (-) \frac{E}{\mu} + \sigma P - \frac{\mathbf{k}_\parallel^2}{k_\mathrm{F}^2}} , 
        \label{eq:WVfm}
    \end{equation}
    where $ P = \Delta_\mathrm{XC}/(2\mu) $ measures the spin polarization and $ k_\mathrm{F} = \sqrt{2m\mu}/\hbar $ is the Fermi wave vector, and the spinors are 
    \begin{equation}
        \chi_\mathrm{e}^\sigma = \left[ \chi^\sigma , \mathbf{0} \right]^\top \quad \quad \quad \text{and} \quad \quad \quad \chi_\mathrm{h}^\sigma = \left[ \mathbf{0} , \chi^{-\sigma} \right]^\top 
    \end{equation}
    with 
    \begin{equation}
        \chi^\sigma = \frac{1}{\sqrt{2}} \left[ \begin{matrix} \sigma \sqrt{1 + \sigma \cos(\Theta)} \mathrm{e}^{-\mathrm{i} \Phi} \\ \sqrt{1 - \sigma \cos(\Theta)} \end{matrix} \right] . 
    \end{equation}
    In S, the wave vectors of electronlike~(holelike) quasiparticles are 
    \begin{equation}
        q_\mathrm{e \, (h)} = k_\mathrm{F} \sqrt{1 + (-) \frac{\sqrt{E^2 - \Delta_0^2}}{\mu} - \frac{\mathbf{k}_\parallel^2}{k_\mathrm{F}^2}} , 
    \end{equation}
    while $ u $ and $ v $ in the spinors refer (at $ E>0 $) to the usual BCS coherence factors with 
    \begin{equation}
        u^2(E) = \frac{1}{2} \left( 1 + \frac{\sqrt{E^2-\Delta_0^2}}{E} \right) = 1-v^2(E) .
        \label{eq:CoherenceFactors}
    \end{equation}
    The scattering coefficients $ r_\mathrm{e}^{\sigma,(-)\sigma} $, $ r_\mathrm{h}^{\sigma,(-)\sigma} $, $ t_\mathrm{e}^{\sigma,(-)\sigma} $, and $ t_\mathrm{h}^{\sigma,(-)\sigma} $ correspond to (spin-flip) spin-conserving specular reflections, (spin-conserving) spin-flip ARs, and (spin-flip) spin-conserving transmissions into the electronlike and holelike quasiparticle bands in S, respectively.

    The interplay of the chiral SOC term with an arbitrarily aligned exchange field inside F$ ' $ makes the analytical expressions for the wave vectors and spinors in this region rather cumbersome. 
    We therefore determine the wave vectors numerically from  
    \footnotesize 
    \begin{multline}
        p^4 - 2 \left( k_\mathrm{F}^2 \pm \frac{2mE}{\hbar^2} - \frac{2m V_0}{\hbar^2} + 2 k_\mathrm{F}^2 \lambda_\alpha^2 - \mathbf{k}_\parallel^2 \right) p^2 
        \pm 4 k_\mathrm{F}^3 \lambda_\alpha P' \cos(\Theta) p \\ 
        + \left( k_\mathrm{F}^2 \pm \frac{2mE}{\hbar^2} - \frac{2m V_0}{\hbar^2} - \mathbf{k}_\parallel^2 \right)^2 
        - (k_\mathrm{F}^2 P')^2 = 0 , 
        \label{eq:WVChiral}
    \end{multline} 
    \normalsize 
    which yields four independent solutions corresponding to the wave vectors of right-(left-)propagating electrons with a dominant spin-up and spin-down content (due to the interplay of SOC and ferromagnetic exchange, the spin contents of the bands are mixed as shown in~Fig.~\ref{fig:2}), $ p_{\mathrm{e},+ (-)}^\Uparrow $ and $ p_{\mathrm{e},+ (-)}^\Downarrow $, when taking the upper sign in Eq.~\eqref{eq:WVChiral}; for holes, we analogously obtain $ p_{\mathrm{h},+ (-)}^\Uparrow $ and $ p_{\mathrm{h},+ (-)}^\Downarrow $ from the lower sign in Eq.~\eqref{eq:WVChiral}. 
    The corresponding spinors have the form 
    {\scriptsize 
    \begin{align}
        \phi(p_{\mathrm{e},\pm}^\Uparrow) &\propto \left[ \begin{matrix} (\tilde{p}_{\mathrm{e},\pm}^\Uparrow)^2 - \frac{E}{\mu} + \frac{V_0}{\mu} - 2 \lambda_\alpha \tilde{p}_{\mathrm{e},\pm}^\Uparrow + \left[ P' \cos(\Theta) - 1 \right] + \tilde{\mathbf{k}}_\parallel^2 \\ P' \sin(\Theta) \mathrm{e}^{\mathrm{i} \Phi} \\ 0 \\ 0 \end{matrix} \right] , \label{eq:spinorChiral1} \\
        \phi(p_{\mathrm{e},\pm}^\Downarrow) &\propto \left[ \begin{matrix} P' \sin(\Theta) \mathrm{e}^{-\mathrm{i} \Phi} \\ (\tilde{p}_{\mathrm{e},\pm}^\Downarrow)^2 - \frac{E}{\mu} + \frac{V_0}{\mu} + 2 \lambda_\alpha \tilde{p}_{\mathrm{e},\pm}^\Downarrow - \left[ P' \cos(\Theta) + 1 \right] + \tilde{\mathbf{k}}_\parallel^2 \\ 0 \\ 0 \end{matrix} \right] , \label{eq:spinorChiral2} \\ 
        \phi(p_{\mathrm{h},\pm}^\Uparrow) &\propto \left[ \begin{matrix} 0 \\ 0 \\ - P' \sin(\Theta) \mathrm{e}^{-\mathrm{i} \Phi} \\ (\tilde{p}_{\mathrm{h},\pm}^\Uparrow)^2 + \frac{E}{\mu} + \frac{V_0}{\mu} + 2 \lambda_\alpha \tilde{p}_{\mathrm{h},\pm}^\Uparrow + \left[ P' \cos(\Theta) - 1 \right] + \tilde{\mathbf{k}}_\parallel^2 \end{matrix} \right] , \label{eq:spinorChiral3} \\
        \intertext{\normalsize and} 
        \phi(p_{\mathrm{h},\pm}^\Downarrow) &\propto \left[ \begin{matrix} 0 \\ 0 \\ (\tilde{p}_{\mathrm{h},\pm}^\Downarrow)^2 + \frac{E}{\mu} + \frac{V_0}{\mu} - 2 \lambda_\alpha \tilde{p}_{\mathrm{h},\pm}^\Downarrow - \left[ P' \cos(\Theta) + 1 \right] + \tilde{\mathbf{k}}_\parallel^2 \\ - P' \sin(\Theta) \mathrm{e}^{\mathrm{i} \Phi} \end{matrix} \right] ,  \label{eq:spinorChiral4}
    \end{align}}
    where the ``tilde wave vectors'' are obtained dividing the above-stated expressions of the wave vectors by the Fermi wave vector~$ k_\mathrm{F} $. 
    The strength of the chiral SOC is quantified by the dimensionless parameter $ \lambda_\alpha = m \alpha / (\hbar^2 k_\mathrm{F}) $, while $ P' = \Delta_\mathrm{XC}'/(2\mu) $ is the spin polarization of F$ ' $.

    Note that the wave vectors following from Eq.~\eqref{eq:WVChiral} reduce to the simple wave vectors in the F region~[cf. Eq.~\eqref{eq:WVfm}] if the chiral SOC is absent ($ \lambda_\alpha = 0 $) and moreover $ P'=P $. 
    At $ \lambda_\alpha \neq 0 $, rather simple analytical results can also be obtained if the magnetization is aligned (anti)parallel to the chiral axis, i.e., along the $ \pm \hat{z} $-direction~($ \Theta = 0 $, $ \pi $). 
    In this case, solving Eq.~\eqref{eq:WVChiral} yields 
    \begin{align}
        p_{\mathrm{e},\pm}^\Uparrow &= k_\mathrm{F} \left( -\lambda_\alpha \pm \sqrt{1 + \frac{E}{\mu} + \lambda_\alpha^2 + P' - \frac{\mathbf{k}_\parallel^2}{k_\mathrm{F}^2} } \right) , \label{eq:WVFPrime1} \\
        p_{\mathrm{e},\pm}^\Downarrow &= k_\mathrm{F} \left( \phantom{-} \lambda_\alpha \pm \sqrt{1 + \frac{E}{\mu} + \lambda_\alpha^2 - P' - \frac{\mathbf{k}_\parallel^2}{k_\mathrm{F}^2} } \right) , \label{eq:WVFPrime2} \\
        p_{\mathrm{h},\pm}^\Uparrow &= k_\mathrm{F} \left( \phantom{-} \lambda_\alpha \pm \sqrt{1 - \frac{E}{\mu} + \lambda_\alpha^2 + P' - \frac{\mathbf{k}_\parallel^2}{k_\mathrm{F}^2} } \right) , \\
        p_{\mathrm{h},\pm}^\Downarrow &= k_\mathrm{F} \left( -\lambda_\alpha \pm \sqrt{1 - \frac{E}{\mu} + \lambda_\alpha^2 - P' - \frac{\mathbf{k}_\parallel^2}{k_\mathrm{F}^2} } \right) , 
    \end{align}
    from which we see that the SOC can be gauged away using~$ \Psi^\sigma (\mathbf{r}) \mapsto \mathrm{e}^{-\mathrm{i} \sigma m \alpha z / \hbar^2} \, \Psi^\sigma (\mathbf{r}) = \mathrm{e}^{-\mathrm{i} \sigma \lambda_\alpha k_\mathrm{F} z } \, \Psi^\sigma (\mathbf{r})$~\cite{Aleiner2001,*Aleiner2001Erratum,Stano2005}, as mentioned in the main text, and the SCISS effect needs to vanish. 
    The spinors in Eqs.~\eqref{eq:spinorChiral1}--\eqref{eq:spinorChiral4} reduce then simultaneously to the eigenstates of $ \mathrm{diag}[ \hat{\sigma}_z , \hat{\sigma}_z ] $, i.e., $ \phi(p_{\mathrm{e},\pm}^\Uparrow) \propto [1,0,0,0]^\top $, $ \phi(p_{\mathrm{e},\pm}^\Downarrow) \propto [0,1,0,0]^\top $, $ \phi(p_{\mathrm{h},\pm}^\Uparrow) \propto [0,0,0,1]^\top $, and $ \phi(p_{\mathrm{h},\pm}^\Downarrow) \propto [0,0,1,0]^\top $~(note that we assumed $ V_0=0 $ for simplicity).

    To obtain the specular-reflection and AR probabilities, $ R_\mathrm{e}^\sigma(E) $ and $ R_\mathrm{h}^\sigma(E) $, which we need to substitute into Eq.~\eqref{eq:BTKconductance} to calculate the differential conductance~$ G $, we apply the interfacial ($ z=0 $ and $ z=d $) boundary conditions 
    \begin{equation}
        \psi^\sigma(z)\big|_{z=0_-} = \psi^\sigma(z)\big|_{z=0_+} , \hspace{5 pt}   
        \psi^\sigma(z)\big|_{z=d_-} = \psi^\sigma(z)\big|_{z=d_+} ,
    \end{equation}
    \begin{multline}
        [\psi^{\sigma}(z)]' \big|_{z=0_+} - [\psi^{\sigma}(z)]' \big|_{z=0_-} = \big\{ 2k_\mathrm{F} Z \\
        - \mathrm{i}k_\mathrm{F} \lambda_\alpha \mathrm{diag}[\hat{\sigma}_z,\hat{\sigma}_z] \big\} \psi^\sigma(z) \big|_{z=0} , 
    \end{multline} 
    and 
    \begin{multline}
        [\psi^{\sigma}(z)]' \big|_{z=d_+} - [\psi^{\sigma}(z)]' \big|_{z=d_-} = \big\{ 2k_\mathrm{F} Z \\
        + \mathrm{i}k_\mathrm{F} \lambda_\alpha \mathrm{diag}[\hat{\sigma}_z,\hat{\sigma}_z] \big\} \psi^\sigma(z) \big|_{z=d} 
    \end{multline}
    to the scattering states in~Eqs.~\eqref{eq:StatesF}--\eqref{eq:StatesS}, and numerically solve the resulting linear system of equations. The dimensionless parameter $ Z = m V_\mathrm{B} d_\mathrm{B} / (\hbar^2 k_\mathrm{F}) $ quantifies the transparency $ \tau = 1/(1+Z^2) $ of the deltalike tunneling barriers at the F/F$ ' $ and F$ ' $/S interfaces. The total (including spin-conserving and spin-flip scatterings) specular-reflection and AR probabilities at energy $ E $ are then given by 
    \begin{align}
        R_\mathrm{e}^\sigma(E) &= \big| r_\mathrm{e}^{\sigma,\sigma}(E) \big|^2 + \frac{k_\mathrm{e}^{-\sigma}}{k_\mathrm{e}^\sigma} \big| r_\mathrm{e}^{\sigma,-\sigma}(E) \big|^2 
        \intertext{and}
        R_\mathrm{h}^\sigma(E) &= \frac{k_\mathrm{h}^{-\sigma}}{k_\mathrm{e}^\sigma} \big| r_\mathrm{h}^{\sigma,-\sigma}(E) \big|^2 + \frac{k_\mathrm{h}^{\sigma}}{k_\mathrm{e}^\sigma} \big| r_\mathrm{h}^{\sigma,\sigma}(E) \big|^2 , 
    \end{align}
    respectively.

    \bibliography{paper}

\begin{thebibliography}{66}%
\makeatletter
\providecommand \@ifxundefined [1]{%
 \@ifx{#1\undefined}
}%
\providecommand \@ifnum [1]{%
 \ifnum #1\expandafter \@firstoftwo
 \else \expandafter \@secondoftwo
 \fi
}%
\providecommand \@ifx [1]{%
 \ifx #1\expandafter \@firstoftwo
 \else \expandafter \@secondoftwo
 \fi
}%
\providecommand \natexlab [1]{#1}%
\providecommand \enquote  [1]{``#1''}%
\providecommand \bibnamefont  [1]{#1}%
\providecommand \bibfnamefont [1]{#1}%
\providecommand \citenamefont [1]{#1}%
\providecommand \href@noop [0]{\@secondoftwo}%
\providecommand \href [0]{\begingroup \@sanitize@url \@href}%
\providecommand \@href[1]{\@@startlink{#1}\@@href}%
\providecommand \@@href[1]{\endgroup#1\@@endlink}%
\providecommand \@sanitize@url [0]{\catcode `\\12\catcode `\$12\catcode
  `\&12\catcode `\#12\catcode `\^12\catcode `\_12\catcode `\%12\relax}%
\providecommand \@@startlink[1]{}%
\providecommand \@@endlink[0]{}%
\providecommand \url  [0]{\begingroup\@sanitize@url \@url }%
\providecommand \@url [1]{\endgroup\@href {#1}{\urlprefix }}%
\providecommand \urlprefix  [0]{URL }%
\providecommand \Eprint [0]{\href }%
\providecommand \doibase [0]{https://doi.org/}%
\providecommand \selectlanguage [0]{\@gobble}%
\providecommand \bibinfo  [0]{\@secondoftwo}%
\providecommand \bibfield  [0]{\@secondoftwo}%
\providecommand \translation [1]{[#1]}%
\providecommand \BibitemOpen [0]{}%
\providecommand \bibitemStop [0]{}%
\providecommand \bibitemNoStop [0]{.\EOS\space}%
\providecommand \EOS [0]{\spacefactor3000\relax}%
\providecommand \BibitemShut  [1]{\csname bibitem#1\endcsname}%
\let\auto@bib@innerbib\@empty
\bibitem [{\citenamefont {Göhler}\ \emph {et~al.}(2011)\citenamefont
  {Göhler}, \citenamefont {Hamelbeck}, \citenamefont {Markus}, \citenamefont
  {Kettner}, \citenamefont {Hanne}, \citenamefont {Vager}, \citenamefont
  {Naaman},\ and\ \citenamefont {Zacharias}}]{Goehler2011}%
  \BibitemOpen
  \bibfield  {author} {\bibinfo {author} {\bibfnamefont {B.}~\bibnamefont
  {Göhler}}, \bibinfo {author} {\bibfnamefont {V.}~\bibnamefont {Hamelbeck}},
  \bibinfo {author} {\bibfnamefont {T.~Z.}\ \bibnamefont {Markus}}, \bibinfo
  {author} {\bibfnamefont {M.}~\bibnamefont {Kettner}}, \bibinfo {author}
  {\bibfnamefont {G.~F.}\ \bibnamefont {Hanne}}, \bibinfo {author}
  {\bibfnamefont {Z.}~\bibnamefont {Vager}}, \bibinfo {author} {\bibfnamefont
  {R.}~\bibnamefont {Naaman}},\ and\ \bibinfo {author} {\bibfnamefont
  {H.}~\bibnamefont {Zacharias}},\ }\bibfield  {title} {\bibinfo {title} {{Spin
  Selectivity in Electron Transmission Through Self-Assembled Monolayers of
  Double-Stranded DNA}},\ }\href {https://doi.org/10.1126/science.1199339}
  {\bibfield  {journal} {\bibinfo  {journal} {Science}\ }\textbf {\bibinfo
  {volume} {331}},\ \bibinfo {pages} {894} (\bibinfo {year} {2011})},\ \Eprint
  {https://arxiv.org/abs/https://www.science.org/doi/pdf/10.1126/science.1199339}
  {https://www.science.org/doi/pdf/10.1126/science.1199339} \BibitemShut
  {NoStop}%
\bibitem [{\citenamefont {Naaman}\ and\ \citenamefont
  {Waldeck}(2012)}]{Naaman2012}%
  \BibitemOpen
  \bibfield  {author} {\bibinfo {author} {\bibfnamefont {R.}~\bibnamefont
  {Naaman}}\ and\ \bibinfo {author} {\bibfnamefont {D.~H.}\ \bibnamefont
  {Waldeck}},\ }\bibfield  {title} {\bibinfo {title} {{Chiral-Induced Spin
  Selectivity Effect}},\ }\href {https://doi.org/10.1021/jz300793y} {\bibfield
  {journal} {\bibinfo  {journal} {J. Phys. Chem. Lett.}\ }\textbf {\bibinfo
  {volume} {3}},\ \bibinfo {pages} {2178} (\bibinfo {year} {2012})},\ \Eprint
  {https://arxiv.org/abs/https://pubs.acs.org/jpclcd/article-pdf/3/16/2178/17259564/jz300793y.pdf}
  {https://pubs.acs.org/jpclcd/article-pdf/3/16/2178/17259564/jz300793y.pdf}
  \BibitemShut {NoStop}%
\bibitem [{\citenamefont {Bloom}\ \emph {et~al.}(2024)\citenamefont {Bloom},
  \citenamefont {Paltiel}, \citenamefont {Naaman},\ and\ \citenamefont
  {Waldeck}}]{Bloom2024}%
  \BibitemOpen
  \bibfield  {author} {\bibinfo {author} {\bibfnamefont {B.~P.}\ \bibnamefont
  {Bloom}}, \bibinfo {author} {\bibfnamefont {Y.}~\bibnamefont {Paltiel}},
  \bibinfo {author} {\bibfnamefont {R.}~\bibnamefont {Naaman}},\ and\ \bibinfo
  {author} {\bibfnamefont {D.~H.}\ \bibnamefont {Waldeck}},\ }\bibfield
  {title} {\bibinfo {title} {{Chiral Induced Spin Selectivity}},\ }\href
  {https://doi.org/10.1021/acs.chemrev.3c00661} {\bibfield  {journal} {\bibinfo
   {journal} {Chem. Rev.}\ }\textbf {\bibinfo {volume} {124}},\ \bibinfo
  {pages} {1950} (\bibinfo {year} {2024})},\ \Eprint
  {https://arxiv.org/abs/https://pubs.acs.org/chreay/article-pdf/124/4/1950/1514346/cr3c00661.pdf}
  {https://pubs.acs.org/chreay/article-pdf/124/4/1950/1514346/cr3c00661.pdf}
  \BibitemShut {NoStop}%
\bibitem [{\citenamefont {Xie}\ \emph {et~al.}(2011)\citenamefont {Xie},
  \citenamefont {Markus}, \citenamefont {Cohen}, \citenamefont {Vager},
  \citenamefont {Gutierrez},\ and\ \citenamefont {Naaman}}]{Xie2011}%
  \BibitemOpen
  \bibfield  {author} {\bibinfo {author} {\bibfnamefont {Z.}~\bibnamefont
  {Xie}}, \bibinfo {author} {\bibfnamefont {T.~Z.}\ \bibnamefont {Markus}},
  \bibinfo {author} {\bibfnamefont {S.~R.}\ \bibnamefont {Cohen}}, \bibinfo
  {author} {\bibfnamefont {Z.}~\bibnamefont {Vager}}, \bibinfo {author}
  {\bibfnamefont {R.}~\bibnamefont {Gutierrez}},\ and\ \bibinfo {author}
  {\bibfnamefont {R.}~\bibnamefont {Naaman}},\ }\bibfield  {title} {\bibinfo
  {title} {{Spin Specific Electron Conduction through DNA Oligomers}},\ }\href
  {https://doi.org/10.1021/nl2021637} {\bibfield  {journal} {\bibinfo
  {journal} {Nano Lett.}\ }\textbf {\bibinfo {volume} {11}},\ \bibinfo {pages}
  {4652} (\bibinfo {year} {2011})},\ \Eprint
  {https://arxiv.org/abs/https://pubs.acs.org/nalefd/article-pdf/11/11/4652/17336501/nl2021637.pdf}
  {https://pubs.acs.org/nalefd/article-pdf/11/11/4652/17336501/nl2021637.pdf}
  \BibitemShut {NoStop}%
\bibitem [{\citenamefont {Xie}\ \emph {et~al.}(2012)\citenamefont {Xie},
  \citenamefont {Markus}, \citenamefont {Cohen}, \citenamefont {Vager},
  \citenamefont {Gutierrez},\ and\ \citenamefont {Naaman}}]{Xie2011Erratum}%
  \BibitemOpen
  \bibfield  {author} {\bibinfo {author} {\bibfnamefont {Z.}~\bibnamefont
  {Xie}}, \bibinfo {author} {\bibfnamefont {T.~Z.}\ \bibnamefont {Markus}},
  \bibinfo {author} {\bibfnamefont {S.~R.}\ \bibnamefont {Cohen}}, \bibinfo
  {author} {\bibfnamefont {Z.}~\bibnamefont {Vager}}, \bibinfo {author}
  {\bibfnamefont {R.}~\bibnamefont {Gutierrez}},\ and\ \bibinfo {author}
  {\bibfnamefont {R.}~\bibnamefont {Naaman}},\ }\bibfield  {title} {\bibinfo
  {title} {{Correction to Spin Specific Electron Conduction through DNA
  Oligomers}},\ }\href {https://doi.org/10.1021/nl2042062} {\bibfield
  {journal} {\bibinfo  {journal} {Nano Lett.}\ }\textbf {\bibinfo {volume}
  {12}},\ \bibinfo {pages} {523} (\bibinfo {year} {2012})},\ \Eprint
  {https://arxiv.org/abs/https://pubs.acs.org/nalefd/article-pdf/12/1/523/17351433/nl2042062.pdf}
  {https://pubs.acs.org/nalefd/article-pdf/12/1/523/17351433/nl2042062.pdf}
  \BibitemShut {NoStop}%
\bibitem [{\citenamefont {Yang}\ \emph {et~al.}(2019)\citenamefont {Yang},
  \citenamefont {van~der Wal},\ and\ \citenamefont {van Wees}}]{Yang2019}%
  \BibitemOpen
  \bibfield  {author} {\bibinfo {author} {\bibfnamefont {X.}~\bibnamefont
  {Yang}}, \bibinfo {author} {\bibfnamefont {C.~H.}\ \bibnamefont {van~der
  Wal}},\ and\ \bibinfo {author} {\bibfnamefont {B.~J.}\ \bibnamefont {van
  Wees}},\ }\bibfield  {title} {\bibinfo {title} {{Spin-dependent electron
  transmission model for chiral molecules in mesoscopic devices}},\ }\href
  {https://doi.org/10.1103/PhysRevB.99.024418} {\bibfield  {journal} {\bibinfo
  {journal} {Phys. Rev. B}\ }\textbf {\bibinfo {volume} {99}},\ \bibinfo
  {pages} {024418} (\bibinfo {year} {2019})}\BibitemShut {NoStop}%
\bibitem [{\citenamefont {Naaman}\ and\ \citenamefont
  {Waldeck}(2020)}]{Naaman2020}%
  \BibitemOpen
  \bibfield  {author} {\bibinfo {author} {\bibfnamefont {R.}~\bibnamefont
  {Naaman}}\ and\ \bibinfo {author} {\bibfnamefont {D.~H.}\ \bibnamefont
  {Waldeck}},\ }\bibfield  {title} {\bibinfo {title} {{Comment on
  ``Spin-dependent electron transmission model for chiral molecules in
  mesoscopic devices''}},\ }\href {https://doi.org/10.1103/PhysRevB.101.026403}
  {\bibfield  {journal} {\bibinfo  {journal} {Phys. Rev. B}\ }\textbf {\bibinfo
  {volume} {101}},\ \bibinfo {pages} {026403} (\bibinfo {year}
  {2020})}\BibitemShut {NoStop}%
\bibitem [{\citenamefont {Yang}\ \emph
  {et~al.}(2020{\natexlab{a}})\citenamefont {Yang}, \citenamefont {van~der
  Wal},\ and\ \citenamefont {van Wees}}]{Yang2020}%
  \BibitemOpen
  \bibfield  {author} {\bibinfo {author} {\bibfnamefont {X.}~\bibnamefont
  {Yang}}, \bibinfo {author} {\bibfnamefont {C.~H.}\ \bibnamefont {van~der
  Wal}},\ and\ \bibinfo {author} {\bibfnamefont {B.~J.}\ \bibnamefont {van
  Wees}},\ }\bibfield  {title} {\bibinfo {title} {{Reply to ``Comment on
  `Spin-dependent electron transmission model for chiral molecules in
  mesoscopic devices''}},\ }\href {https://doi.org/10.1103/PhysRevB.101.026404}
  {\bibfield  {journal} {\bibinfo  {journal} {Phys. Rev. B}\ }\textbf {\bibinfo
  {volume} {101}},\ \bibinfo {pages} {026404} (\bibinfo {year}
  {2020}{\natexlab{a}})}\BibitemShut {NoStop}%
\bibitem [{\citenamefont {Evers}\ \emph {et~al.}(2022)\citenamefont {Evers},
  \citenamefont {Aharony}, \citenamefont {Bar-Gill}, \citenamefont
  {Entin-Wohlman}, \citenamefont {Hedegård}, \citenamefont {Hod},
  \citenamefont {Jelinek}, \citenamefont {Kamieniarz}, \citenamefont
  {Lemeshko}, \citenamefont {Michaeli}, \citenamefont {Mujica}, \citenamefont
  {Naaman}, \citenamefont {Paltiel}, \citenamefont {Refaely-Abramson},
  \citenamefont {Tal}, \citenamefont {Thijssen}, \citenamefont {Thoss},
  \citenamefont {van Ruitenbeek}, \citenamefont {Venkataraman}, \citenamefont
  {Waldeck}, \citenamefont {Yan},\ and\ \citenamefont {Kronik}}]{Evers2022}%
  \BibitemOpen
  \bibfield  {author} {\bibinfo {author} {\bibfnamefont {F.}~\bibnamefont
  {Evers}}, \bibinfo {author} {\bibfnamefont {A.}~\bibnamefont {Aharony}},
  \bibinfo {author} {\bibfnamefont {N.}~\bibnamefont {Bar-Gill}}, \bibinfo
  {author} {\bibfnamefont {O.}~\bibnamefont {Entin-Wohlman}}, \bibinfo {author}
  {\bibfnamefont {P.}~\bibnamefont {Hedegård}}, \bibinfo {author}
  {\bibfnamefont {O.}~\bibnamefont {Hod}}, \bibinfo {author} {\bibfnamefont
  {P.}~\bibnamefont {Jelinek}}, \bibinfo {author} {\bibfnamefont
  {G.}~\bibnamefont {Kamieniarz}}, \bibinfo {author} {\bibfnamefont
  {M.}~\bibnamefont {Lemeshko}}, \bibinfo {author} {\bibfnamefont
  {K.}~\bibnamefont {Michaeli}}, \bibinfo {author} {\bibfnamefont
  {V.}~\bibnamefont {Mujica}}, \bibinfo {author} {\bibfnamefont
  {R.}~\bibnamefont {Naaman}}, \bibinfo {author} {\bibfnamefont
  {Y.}~\bibnamefont {Paltiel}}, \bibinfo {author} {\bibfnamefont
  {S.}~\bibnamefont {Refaely-Abramson}}, \bibinfo {author} {\bibfnamefont
  {O.}~\bibnamefont {Tal}}, \bibinfo {author} {\bibfnamefont {J.}~\bibnamefont
  {Thijssen}}, \bibinfo {author} {\bibfnamefont {M.}~\bibnamefont {Thoss}},
  \bibinfo {author} {\bibfnamefont {J.~M.}\ \bibnamefont {van Ruitenbeek}},
  \bibinfo {author} {\bibfnamefont {L.}~\bibnamefont {Venkataraman}}, \bibinfo
  {author} {\bibfnamefont {D.~H.}\ \bibnamefont {Waldeck}}, \bibinfo {author}
  {\bibfnamefont {B.}~\bibnamefont {Yan}},\ and\ \bibinfo {author}
  {\bibfnamefont {L.}~\bibnamefont {Kronik}},\ }\bibfield  {title} {\bibinfo
  {title} {{Theory of Chirality Induced Spin Selectivity: Progress and
  Challenges}},\ }\href
  {https://doi.org/https://doi.org/10.1002/adma.202106629} {\bibfield
  {journal} {\bibinfo  {journal} {Adv. Mater.}\ }\textbf {\bibinfo {volume}
  {34}},\ \bibinfo {pages} {2106629} (\bibinfo {year} {2022})}\BibitemShut
  {NoStop}%
\bibitem [{\citenamefont {Foo}\ \emph {et~al.}(2025)\citenamefont {Foo},
  \citenamefont {Kermiche}, \citenamefont {Chowdhury}, \citenamefont {Aiello},\
  and\ \citenamefont {Smith}}]{Foo2025}%
  \BibitemOpen
  \bibfield  {author} {\bibinfo {author} {\bibfnamefont {Y.~X.}\ \bibnamefont
  {Foo}}, \bibinfo {author} {\bibfnamefont {A.}~\bibnamefont {Kermiche}},
  \bibinfo {author} {\bibfnamefont {F.~T.}\ \bibnamefont {Chowdhury}}, \bibinfo
  {author} {\bibfnamefont {C.~D.}\ \bibnamefont {Aiello}},\ and\ \bibinfo
  {author} {\bibfnamefont {L.~D.}\ \bibnamefont {Smith}},\ }\bibfield  {title}
  {\bibinfo {title} {{Mind the gap: From resolving theoretical foundations of
  chiral(ity)-induced spin selectivity to pioneering implementations in quantum
  sensing}},\ }\href {https://doi.org/10.1063/5.0244306} {\bibfield  {journal}
  {\bibinfo  {journal} {Chem. Phys. Rev.}\ }\textbf {\bibinfo {volume} {6}},\
  \bibinfo {pages} {031306} (\bibinfo {year} {2025})}\BibitemShut {NoStop}%
\bibitem [{\citenamefont {Sala}\ \emph {et~al.}(2026)\citenamefont {Sala},
  \citenamefont {Behera}, \citenamefont {Karmakar}, \citenamefont {Moioli},
  \citenamefont {Martinazzo},\ and\ \citenamefont {Cococcioni}}]{Sala2026}%
  \BibitemOpen
  \bibfield  {author} {\bibinfo {author} {\bibfnamefont {R.}~\bibnamefont
  {Sala}}, \bibinfo {author} {\bibfnamefont {S.~K.}\ \bibnamefont {Behera}},
  \bibinfo {author} {\bibfnamefont {A.~R.}\ \bibnamefont {Karmakar}}, \bibinfo
  {author} {\bibfnamefont {M.}~\bibnamefont {Moioli}}, \bibinfo {author}
  {\bibfnamefont {R.}~\bibnamefont {Martinazzo}},\ and\ \bibinfo {author}
  {\bibfnamefont {M.}~\bibnamefont {Cococcioni}},\ }\href
  {https://arxiv.org/abs/2601.20475} {\bibinfo {title} {{Spin-orbit coupling
  and beyond in Chiral-Induced Spin Selectivity}}} (\bibinfo {year} {2026}),\
  \Eprint {https://arxiv.org/abs/2601.20475} {arXiv:2601.20475
  [cond-mat.other]} \BibitemShut {NoStop}%
\bibitem [{\citenamefont {Datta}(1995)}]{Datta_1995}%
  \BibitemOpen
  \bibfield  {author} {\bibinfo {author} {\bibfnamefont {S.}~\bibnamefont
  {Datta}},\ }\href@noop {} {\emph {\bibinfo {title} {{Electronic Transport in
  Mesoscopic Systems}}}},\ Cambridge Studies in Semiconductor Physics and
  Microelectronic Engineering\ (\bibinfo  {publisher} {Cambridge University
  Press},\ \bibinfo {year} {1995})\BibitemShut {NoStop}%
\bibitem [{\citenamefont {Onsager}(1931{\natexlab{a}})}]{Onsager1931}%
  \BibitemOpen
  \bibfield  {author} {\bibinfo {author} {\bibfnamefont {L.}~\bibnamefont
  {Onsager}},\ }\bibfield  {title} {\bibinfo {title} {{Reciprocal Relations in
  Irreversible Processes. I.}},\ }\href
  {https://doi.org/10.1103/PhysRev.37.405} {\bibfield  {journal} {\bibinfo
  {journal} {Phys. Rev.}\ }\textbf {\bibinfo {volume} {37}},\ \bibinfo {pages}
  {405} (\bibinfo {year} {1931}{\natexlab{a}})}\BibitemShut {NoStop}%
\bibitem [{\citenamefont {Onsager}(1931{\natexlab{b}})}]{Onsager1931a}%
  \BibitemOpen
  \bibfield  {author} {\bibinfo {author} {\bibfnamefont {L.}~\bibnamefont
  {Onsager}},\ }\bibfield  {title} {\bibinfo {title} {{Reciprocal Relations in
  Irreversible Processes. II.}},\ }\href
  {https://doi.org/10.1103/PhysRev.38.2265} {\bibfield  {journal} {\bibinfo
  {journal} {Phys. Rev.}\ }\textbf {\bibinfo {volume} {38}},\ \bibinfo {pages}
  {2265} (\bibinfo {year} {1931}{\natexlab{b}})}\BibitemShut {NoStop}%
\bibitem [{Note1()}]{Note1}%
  \BibitemOpen
  \bibinfo {note} {Note that $ T_\protect \mathrm {h,e} $ in the general
  notation refers to scattering of an incoming electron in F into the hole
  channel, which is basically the AR process whose probability is denoted as~$
  R^\sigma _\protect \mathrm {h} $ in Eq.~(\ref {eq:BTKconductance}), as it is
  usually done within the Blonder--Tinkham--Klapwijk approach~\cite
  {Blonder1982}. Analogously, $ T_\protect \mathrm {e,e} $ in the general
  notation corresponds to specular reflections, indicated by $ R^\sigma
  _\protect \mathrm {e} $ in Eq.~(\ref {eq:BTKconductance}), while the
  quasiparticle transmission probability $ T $ covers both $ T_\protect \mathrm
  {q,e} $ and $ T_\protect \mathrm {q,h} $.}\BibitemShut {Stop}%
\bibitem [{\citenamefont {Yang}\ \emph
  {et~al.}(2020{\natexlab{b}})\citenamefont {Yang}, \citenamefont {van~der
  Wal},\ and\ \citenamefont {van Wees}}]{Yang2020a}%
  \BibitemOpen
  \bibfield  {author} {\bibinfo {author} {\bibfnamefont {X.}~\bibnamefont
  {Yang}}, \bibinfo {author} {\bibfnamefont {C.~H.}\ \bibnamefont {van~der
  Wal}},\ and\ \bibinfo {author} {\bibfnamefont {B.~J.}\ \bibnamefont {van
  Wees}},\ }\bibfield  {title} {\bibinfo {title} {{Detecting Chirality in
  Two-Terminal Electronic Nanodevices}},\ }\href
  {https://doi.org/10.1021/acs.nanolett.0c02417} {\bibfield  {journal}
  {\bibinfo  {journal} {Nano Lett.}\ }\textbf {\bibinfo {volume} {20}},\
  \bibinfo {pages} {6148} (\bibinfo {year} {2020}{\natexlab{b}})},\ \Eprint
  {https://arxiv.org/abs/https://pubs.acs.org/nalefd/article-pdf/20/8/6148/67552219/acs.nanolett.0c02417.pdf}
  {https://pubs.acs.org/nalefd/article-pdf/20/8/6148/67552219/acs.nanolett.0c02417.pdf}
  \BibitemShut {NoStop}%
\bibitem [{\citenamefont {Nakayama}\ \emph {et~al.}(2017)\citenamefont
  {Nakayama}, \citenamefont {Kuno}, \citenamefont {Yamauchi}, \citenamefont
  {Souma}, \citenamefont {Sugawara}, \citenamefont {Oguchi}, \citenamefont
  {Sato},\ and\ \citenamefont {Takahashi}}]{Nakayama2017}%
  \BibitemOpen
  \bibfield  {author} {\bibinfo {author} {\bibfnamefont {K.}~\bibnamefont
  {Nakayama}}, \bibinfo {author} {\bibfnamefont {M.}~\bibnamefont {Kuno}},
  \bibinfo {author} {\bibfnamefont {K.}~\bibnamefont {Yamauchi}}, \bibinfo
  {author} {\bibfnamefont {S.}~\bibnamefont {Souma}}, \bibinfo {author}
  {\bibfnamefont {K.}~\bibnamefont {Sugawara}}, \bibinfo {author}
  {\bibfnamefont {T.}~\bibnamefont {Oguchi}}, \bibinfo {author} {\bibfnamefont
  {T.}~\bibnamefont {Sato}},\ and\ \bibinfo {author} {\bibfnamefont
  {T.}~\bibnamefont {Takahashi}},\ }\bibfield  {title} {\bibinfo {title} {{Band
  splitting and Weyl nodes in trigonal tellurium studied by angle-resolved
  photoemission spectroscopy and density functional theory}},\ }\href
  {https://doi.org/10.1103/PhysRevB.95.125204} {\bibfield  {journal} {\bibinfo
  {journal} {Phys. Rev. B}\ }\textbf {\bibinfo {volume} {95}},\ \bibinfo
  {pages} {125204} (\bibinfo {year} {2017})}\BibitemShut {NoStop}%
\bibitem [{\citenamefont {Zhu}\ \emph {et~al.}(2017)\citenamefont {Zhu},
  \citenamefont {Cai}, \citenamefont {Yi}, \citenamefont {Chen}, \citenamefont
  {Dai}, \citenamefont {Niu}, \citenamefont {Guo}, \citenamefont {Xie},
  \citenamefont {Liu}, \citenamefont {Cho}, \citenamefont {Jia},\ and\
  \citenamefont {Zhang}}]{Zhu2017}%
  \BibitemOpen
  \bibfield  {author} {\bibinfo {author} {\bibfnamefont {Z.}~\bibnamefont
  {Zhu}}, \bibinfo {author} {\bibfnamefont {X.}~\bibnamefont {Cai}}, \bibinfo
  {author} {\bibfnamefont {S.}~\bibnamefont {Yi}}, \bibinfo {author}
  {\bibfnamefont {J.}~\bibnamefont {Chen}}, \bibinfo {author} {\bibfnamefont
  {Y.}~\bibnamefont {Dai}}, \bibinfo {author} {\bibfnamefont {C.}~\bibnamefont
  {Niu}}, \bibinfo {author} {\bibfnamefont {Z.}~\bibnamefont {Guo}}, \bibinfo
  {author} {\bibfnamefont {M.}~\bibnamefont {Xie}}, \bibinfo {author}
  {\bibfnamefont {F.}~\bibnamefont {Liu}}, \bibinfo {author} {\bibfnamefont
  {J.-H.}\ \bibnamefont {Cho}}, \bibinfo {author} {\bibfnamefont
  {Y.}~\bibnamefont {Jia}},\ and\ \bibinfo {author} {\bibfnamefont
  {Z.}~\bibnamefont {Zhang}},\ }\bibfield  {title} {\bibinfo {title}
  {{Multivalency-Driven Formation of Te-Based Monolayer Materials: A Combined
  First-Principles and Experimental study}},\ }\href
  {https://doi.org/10.1103/PhysRevLett.119.106101} {\bibfield  {journal}
  {\bibinfo  {journal} {Phys. Rev. Lett.}\ }\textbf {\bibinfo {volume} {119}},\
  \bibinfo {pages} {106101} (\bibinfo {year} {2017})}\BibitemShut {NoStop}%
\bibitem [{\citenamefont {Sakano}\ \emph {et~al.}(2020)\citenamefont {Sakano},
  \citenamefont {Hirayama}, \citenamefont {Takahashi}, \citenamefont {Akebi},
  \citenamefont {Nakayama}, \citenamefont {Kuroda}, \citenamefont {Taguchi},
  \citenamefont {Yoshikawa}, \citenamefont {Miyamoto}, \citenamefont {Okuda},
  \citenamefont {Ono}, \citenamefont {Kumigashira}, \citenamefont {Ideue},
  \citenamefont {Iwasa}, \citenamefont {Mitsuishi}, \citenamefont {Ishizaka},
  \citenamefont {Shin}, \citenamefont {Miyake}, \citenamefont {Murakami},
  \citenamefont {Sasagawa},\ and\ \citenamefont {Kondo}}]{Sakano2020}%
  \BibitemOpen
  \bibfield  {author} {\bibinfo {author} {\bibfnamefont {M.}~\bibnamefont
  {Sakano}}, \bibinfo {author} {\bibfnamefont {M.}~\bibnamefont {Hirayama}},
  \bibinfo {author} {\bibfnamefont {T.}~\bibnamefont {Takahashi}}, \bibinfo
  {author} {\bibfnamefont {S.}~\bibnamefont {Akebi}}, \bibinfo {author}
  {\bibfnamefont {M.}~\bibnamefont {Nakayama}}, \bibinfo {author}
  {\bibfnamefont {K.}~\bibnamefont {Kuroda}}, \bibinfo {author} {\bibfnamefont
  {K.}~\bibnamefont {Taguchi}}, \bibinfo {author} {\bibfnamefont
  {T.}~\bibnamefont {Yoshikawa}}, \bibinfo {author} {\bibfnamefont
  {K.}~\bibnamefont {Miyamoto}}, \bibinfo {author} {\bibfnamefont
  {T.}~\bibnamefont {Okuda}}, \bibinfo {author} {\bibfnamefont
  {K.}~\bibnamefont {Ono}}, \bibinfo {author} {\bibfnamefont {H.}~\bibnamefont
  {Kumigashira}}, \bibinfo {author} {\bibfnamefont {T.}~\bibnamefont {Ideue}},
  \bibinfo {author} {\bibfnamefont {Y.}~\bibnamefont {Iwasa}}, \bibinfo
  {author} {\bibfnamefont {N.}~\bibnamefont {Mitsuishi}}, \bibinfo {author}
  {\bibfnamefont {K.}~\bibnamefont {Ishizaka}}, \bibinfo {author}
  {\bibfnamefont {S.}~\bibnamefont {Shin}}, \bibinfo {author} {\bibfnamefont
  {T.}~\bibnamefont {Miyake}}, \bibinfo {author} {\bibfnamefont
  {S.}~\bibnamefont {Murakami}}, \bibinfo {author} {\bibfnamefont
  {T.}~\bibnamefont {Sasagawa}},\ and\ \bibinfo {author} {\bibfnamefont
  {T.}~\bibnamefont {Kondo}},\ }\bibfield  {title} {\bibinfo {title} {{Radial
  Spin Texture in Elemental Tellurium with Chiral Crystal Structure}},\ }\href
  {https://doi.org/10.1103/PhysRevLett.124.136404} {\bibfield  {journal}
  {\bibinfo  {journal} {Phys. Rev. Lett.}\ }\textbf {\bibinfo {volume} {124}},\
  \bibinfo {pages} {136404} (\bibinfo {year} {2020})}\BibitemShut {NoStop}%
\bibitem [{\citenamefont {Calavalle}\ \emph {et~al.}(2022)\citenamefont
  {Calavalle}, \citenamefont {Suárez-Rodríguez}, \citenamefont
  {Martín-García}, \citenamefont {Johansson}, \citenamefont {Vaz},
  \citenamefont {Yang}, \citenamefont {Maznichenko}, \citenamefont {Ostanin},
  \citenamefont {Mateo-Alonso}, \citenamefont {Chuvilin}, \citenamefont
  {Mertig}, \citenamefont {Gobbi}, \citenamefont {Casanova},\ and\
  \citenamefont {Hueso}}]{Calavalle2022}%
  \BibitemOpen
  \bibfield  {author} {\bibinfo {author} {\bibfnamefont {F.}~\bibnamefont
  {Calavalle}}, \bibinfo {author} {\bibfnamefont {M.}~\bibnamefont
  {Suárez-Rodríguez}}, \bibinfo {author} {\bibfnamefont {B.}~\bibnamefont
  {Martín-García}}, \bibinfo {author} {\bibfnamefont {A.}~\bibnamefont
  {Johansson}}, \bibinfo {author} {\bibfnamefont {D.~C.}\ \bibnamefont {Vaz}},
  \bibinfo {author} {\bibfnamefont {H.}~\bibnamefont {Yang}}, \bibinfo {author}
  {\bibfnamefont {I.~V.}\ \bibnamefont {Maznichenko}}, \bibinfo {author}
  {\bibfnamefont {S.}~\bibnamefont {Ostanin}}, \bibinfo {author} {\bibfnamefont
  {A.}~\bibnamefont {Mateo-Alonso}}, \bibinfo {author} {\bibfnamefont
  {A.}~\bibnamefont {Chuvilin}}, \bibinfo {author} {\bibfnamefont
  {I.}~\bibnamefont {Mertig}}, \bibinfo {author} {\bibfnamefont
  {M.}~\bibnamefont {Gobbi}}, \bibinfo {author} {\bibfnamefont
  {F.}~\bibnamefont {Casanova}},\ and\ \bibinfo {author} {\bibfnamefont
  {L.~E.}\ \bibnamefont {Hueso}},\ }\bibfield  {title} {\bibinfo {title}
  {{Gate-tuneable and chirality-dependent charge-to-spin conversion in
  tellurium nanowires}},\ }\href {https://doi.org/10.1038/s41563-022-01211-7}
  {\bibfield  {journal} {\bibinfo  {journal} {Nat. Mater.}\ }\textbf {\bibinfo
  {volume} {21}},\ \bibinfo {pages} {526} (\bibinfo {year} {2022})}\BibitemShut
  {NoStop}%
\bibitem [{\citenamefont {Bradlyn}\ \emph {et~al.}(2016)\citenamefont
  {Bradlyn}, \citenamefont {Cano}, \citenamefont {Wang}, \citenamefont
  {Vergniory}, \citenamefont {Felser}, \citenamefont {Cava},\ and\
  \citenamefont {Bernevig}}]{Bradlyn2016}%
  \BibitemOpen
  \bibfield  {author} {\bibinfo {author} {\bibfnamefont {B.}~\bibnamefont
  {Bradlyn}}, \bibinfo {author} {\bibfnamefont {J.}~\bibnamefont {Cano}},
  \bibinfo {author} {\bibfnamefont {Z.}~\bibnamefont {Wang}}, \bibinfo {author}
  {\bibfnamefont {M.~G.}\ \bibnamefont {Vergniory}}, \bibinfo {author}
  {\bibfnamefont {C.}~\bibnamefont {Felser}}, \bibinfo {author} {\bibfnamefont
  {R.~J.}\ \bibnamefont {Cava}},\ and\ \bibinfo {author} {\bibfnamefont
  {B.~A.}\ \bibnamefont {Bernevig}},\ }\bibfield  {title} {\bibinfo {title}
  {{Beyond Dirac and Weyl fermions: Unconventional quasiparticles in
  conventional crystals}},\ }\href {https://doi.org/10.1126/science.aaf5037}
  {\bibfield  {journal} {\bibinfo  {journal} {Science}\ }\textbf {\bibinfo
  {volume} {353}},\ \bibinfo {pages} {aaf5037} (\bibinfo {year}
  {2016})}\BibitemShut {NoStop}%
\bibitem [{\citenamefont {Schröter}\ \emph {et~al.}(2019)\citenamefont
  {Schröter}, \citenamefont {Pei}, \citenamefont {Vergniory}, \citenamefont
  {Sun}, \citenamefont {Manna}, \citenamefont {de~Juan}, \citenamefont
  {Krieger}, \citenamefont {Süss}, \citenamefont {Schmidt}, \citenamefont
  {Dudin}, \citenamefont {Bradlyn}, \citenamefont {Kim}, \citenamefont
  {Schmitt}, \citenamefont {Cacho}, \citenamefont {Felser}, \citenamefont
  {Strocov},\ and\ \citenamefont {Chen}}]{Schroeter2019}%
  \BibitemOpen
  \bibfield  {author} {\bibinfo {author} {\bibfnamefont {N.~B.~M.}\
  \bibnamefont {Schröter}}, \bibinfo {author} {\bibfnamefont {D.}~\bibnamefont
  {Pei}}, \bibinfo {author} {\bibfnamefont {M.~G.}\ \bibnamefont {Vergniory}},
  \bibinfo {author} {\bibfnamefont {Y.}~\bibnamefont {Sun}}, \bibinfo {author}
  {\bibfnamefont {K.}~\bibnamefont {Manna}}, \bibinfo {author} {\bibfnamefont
  {F.}~\bibnamefont {de~Juan}}, \bibinfo {author} {\bibfnamefont {J.~A.}\
  \bibnamefont {Krieger}}, \bibinfo {author} {\bibfnamefont {V.}~\bibnamefont
  {Süss}}, \bibinfo {author} {\bibfnamefont {M.}~\bibnamefont {Schmidt}},
  \bibinfo {author} {\bibfnamefont {P.}~\bibnamefont {Dudin}}, \bibinfo
  {author} {\bibfnamefont {B.}~\bibnamefont {Bradlyn}}, \bibinfo {author}
  {\bibfnamefont {T.~K.}\ \bibnamefont {Kim}}, \bibinfo {author} {\bibfnamefont
  {T.}~\bibnamefont {Schmitt}}, \bibinfo {author} {\bibfnamefont
  {C.}~\bibnamefont {Cacho}}, \bibinfo {author} {\bibfnamefont
  {C.}~\bibnamefont {Felser}}, \bibinfo {author} {\bibfnamefont {V.~N.}\
  \bibnamefont {Strocov}},\ and\ \bibinfo {author} {\bibfnamefont
  {Y.}~\bibnamefont {Chen}},\ }\bibfield  {title} {\bibinfo {title} {{Chiral
  topological semimetal with multifold band crossings and long Fermi arcs}},\
  }\href {https://doi.org/10.1038/s41567-019-0511-y} {\bibfield  {journal}
  {\bibinfo  {journal} {Nat. Phys.}\ }\textbf {\bibinfo {volume} {15}},\
  \bibinfo {pages} {759} (\bibinfo {year} {2019})}\BibitemShut {NoStop}%
\bibitem [{\citenamefont {Krieger}\ \emph {et~al.}(2024)\citenamefont
  {Krieger}, \citenamefont {Stolz}, \citenamefont {Robredo}, \citenamefont
  {Manna}, \citenamefont {McFarlane}, \citenamefont {Date}, \citenamefont
  {Pal}, \citenamefont {Yang}, \citenamefont {Guedes}, \citenamefont {Dil},
  \citenamefont {Polley}, \citenamefont {Leandersson}, \citenamefont {Shekhar},
  \citenamefont {Borrmann}, \citenamefont {Yang}, \citenamefont {Lin},
  \citenamefont {Strocov}, \citenamefont {Caputo}, \citenamefont {Watson},
  \citenamefont {Kim}, \citenamefont {Cacho}, \citenamefont {Mazzola},
  \citenamefont {Fujii}, \citenamefont {Vobornik}, \citenamefont {Parkin},
  \citenamefont {Bradlyn}, \citenamefont {Felser}, \citenamefont {Vergniory},\
  and\ \citenamefont {Schröter}}]{Krieger2024}%
  \BibitemOpen
  \bibfield  {author} {\bibinfo {author} {\bibfnamefont {J.~A.}\ \bibnamefont
  {Krieger}}, \bibinfo {author} {\bibfnamefont {S.}~\bibnamefont {Stolz}},
  \bibinfo {author} {\bibfnamefont {I.}~\bibnamefont {Robredo}}, \bibinfo
  {author} {\bibfnamefont {K.}~\bibnamefont {Manna}}, \bibinfo {author}
  {\bibfnamefont {E.~C.}\ \bibnamefont {McFarlane}}, \bibinfo {author}
  {\bibfnamefont {M.}~\bibnamefont {Date}}, \bibinfo {author} {\bibfnamefont
  {B.}~\bibnamefont {Pal}}, \bibinfo {author} {\bibfnamefont {J.}~\bibnamefont
  {Yang}}, \bibinfo {author} {\bibfnamefont {E.~B.}\ \bibnamefont {Guedes}},
  \bibinfo {author} {\bibfnamefont {J.~H.}\ \bibnamefont {Dil}}, \bibinfo
  {author} {\bibfnamefont {C.~M.}\ \bibnamefont {Polley}}, \bibinfo {author}
  {\bibfnamefont {M.}~\bibnamefont {Leandersson}}, \bibinfo {author}
  {\bibfnamefont {C.}~\bibnamefont {Shekhar}}, \bibinfo {author} {\bibfnamefont
  {H.}~\bibnamefont {Borrmann}}, \bibinfo {author} {\bibfnamefont
  {Q.}~\bibnamefont {Yang}}, \bibinfo {author} {\bibfnamefont {M.}~\bibnamefont
  {Lin}}, \bibinfo {author} {\bibfnamefont {V.~N.}\ \bibnamefont {Strocov}},
  \bibinfo {author} {\bibfnamefont {M.}~\bibnamefont {Caputo}}, \bibinfo
  {author} {\bibfnamefont {M.~D.}\ \bibnamefont {Watson}}, \bibinfo {author}
  {\bibfnamefont {T.~K.}\ \bibnamefont {Kim}}, \bibinfo {author} {\bibfnamefont
  {C.}~\bibnamefont {Cacho}}, \bibinfo {author} {\bibfnamefont
  {F.}~\bibnamefont {Mazzola}}, \bibinfo {author} {\bibfnamefont
  {J.}~\bibnamefont {Fujii}}, \bibinfo {author} {\bibfnamefont
  {I.}~\bibnamefont {Vobornik}}, \bibinfo {author} {\bibfnamefont {S.~S.~P.}\
  \bibnamefont {Parkin}}, \bibinfo {author} {\bibfnamefont {B.}~\bibnamefont
  {Bradlyn}}, \bibinfo {author} {\bibfnamefont {C.}~\bibnamefont {Felser}},
  \bibinfo {author} {\bibfnamefont {M.~G.}\ \bibnamefont {Vergniory}},\ and\
  \bibinfo {author} {\bibfnamefont {N.~B.~M.}\ \bibnamefont {Schröter}},\
  }\bibfield  {title} {\bibinfo {title} {{Weyl spin-momentum locking in a
  chiral topological semimetal}},\ }\href
  {https://doi.org/10.1038/s41467-024-47976-0} {\bibfield  {journal} {\bibinfo
  {journal} {Nat. Commun.}\ }\textbf {\bibinfo {volume} {15}},\ \bibinfo
  {pages} {3720} (\bibinfo {year} {2024})}\BibitemShut {NoStop}%
\bibitem [{\citenamefont {Mera~Acosta}\ \emph {et~al.}(2021)\citenamefont
  {Mera~Acosta}, \citenamefont {Yuan}, \citenamefont {Dalpian},\ and\
  \citenamefont {Zunger}}]{MeraAcosta2021}%
  \BibitemOpen
  \bibfield  {author} {\bibinfo {author} {\bibfnamefont {C.}~\bibnamefont
  {Mera~Acosta}}, \bibinfo {author} {\bibfnamefont {L.}~\bibnamefont {Yuan}},
  \bibinfo {author} {\bibfnamefont {G.~M.}\ \bibnamefont {Dalpian}},\ and\
  \bibinfo {author} {\bibfnamefont {A.}~\bibnamefont {Zunger}},\ }\bibfield
  {title} {\bibinfo {title} {{Different shapes of spin textures as a journey
  through the Brillouin zone}},\ }\href
  {https://doi.org/10.1103/PhysRevB.104.104408} {\bibfield  {journal} {\bibinfo
   {journal} {Phys. Rev. B}\ }\textbf {\bibinfo {volume} {104}},\ \bibinfo
  {pages} {104408} (\bibinfo {year} {2021})}\BibitemShut {NoStop}%
\bibitem [{\citenamefont {Gos\'albez-Mart\'{\i}nez}\ \emph
  {et~al.}(2023)\citenamefont {Gos\'albez-Mart\'{\i}nez}, \citenamefont
  {Crepaldi},\ and\ \citenamefont {Yazyev}}]{Gosalbez2023}%
  \BibitemOpen
  \bibfield  {author} {\bibinfo {author} {\bibfnamefont {D.}~\bibnamefont
  {Gos\'albez-Mart\'{\i}nez}}, \bibinfo {author} {\bibfnamefont
  {A.}~\bibnamefont {Crepaldi}},\ and\ \bibinfo {author} {\bibfnamefont
  {O.~V.}\ \bibnamefont {Yazyev}},\ }\bibfield  {title} {\bibinfo {title}
  {{Diversity of radial spin textures in chiral materials}},\ }\href
  {https://doi.org/10.1103/PhysRevB.108.L201114} {\bibfield  {journal}
  {\bibinfo  {journal} {Phys. Rev. B}\ }\textbf {\bibinfo {volume} {108}},\
  \bibinfo {pages} {L201114} (\bibinfo {year} {2023})}\BibitemShut {NoStop}%
\bibitem [{\citenamefont {Bychkov}\ and\ \citenamefont
  {Rashba}(1984{\natexlab{a}})}]{Bychkov1984}%
  \BibitemOpen
  \bibfield  {author} {\bibinfo {author} {\bibfnamefont {Y.~A.}\ \bibnamefont
  {Bychkov}}\ and\ \bibinfo {author} {\bibfnamefont {E.~I.}\ \bibnamefont
  {Rashba}},\ }\bibfield  {title} {\bibinfo {title} {{Oscillatory effects and
  the magnetic susceptibility of carriers in inversion layers}},\ }\href
  {http://stacks.iop.org/0022-3719/17/i=33/a=015?key=crossref.2f8159f54a3070499f32bac53e23f947}
  {\bibfield  {journal} {\bibinfo  {journal} {J. Phys. C}\ }\textbf {\bibinfo
  {volume} {17}},\ \bibinfo {pages} {6039} (\bibinfo {year}
  {1984}{\natexlab{a}})}\BibitemShut {NoStop}%
\bibitem [{\citenamefont {Bychkov}\ and\ \citenamefont
  {Rashba}(1984{\natexlab{b}})}]{Bychkov1984b}%
  \BibitemOpen
  \bibfield  {author} {\bibinfo {author} {\bibfnamefont {Y.~A.}\ \bibnamefont
  {Bychkov}}\ and\ \bibinfo {author} {\bibfnamefont {E.~I.}\ \bibnamefont
  {Rashba}},\ }\bibfield  {title} {\bibinfo {title} {{Properties of a 2D
  electron gas with lifted spectral degeneracy}},\ }\href@noop {} {\bibfield
  {journal} {\bibinfo  {journal} {Pis'ma Zh. Eksp. Teor. Fiz.}\ }\textbf
  {\bibinfo {volume} {39}},\ \bibinfo {pages} {66} (\bibinfo {year}
  {1984}{\natexlab{b}})}\BibitemShut {NoStop}%
\bibitem [{Byc(1984)}]{Bychkov1984c}%
  \BibitemOpen
  \href {http://www.jetpletters.ru/ps/1264/article_19121.shtml} {\bibfield
  {journal} {\bibinfo  {journal} {JETP Lett.}\ }\textbf {\bibinfo {volume}
  {39}},\ \bibinfo {pages} {78} (\bibinfo {year} {1984})}\BibitemShut {NoStop}%
\bibitem [{\citenamefont {Menichetti}\ \emph {et~al.}(2025)\citenamefont
  {Menichetti}, \citenamefont {Cavicchi}, \citenamefont {Lucchesi},
  \citenamefont {Taddei}, \citenamefont {Iannaccone}, \citenamefont
  {Jarillo-Herrero}, \citenamefont {Felser}, \citenamefont {Koppens},\ and\
  \citenamefont {Polini}}]{Menichetti2023}%
  \BibitemOpen
  \bibfield  {author} {\bibinfo {author} {\bibfnamefont {G.}~\bibnamefont
  {Menichetti}}, \bibinfo {author} {\bibfnamefont {L.}~\bibnamefont
  {Cavicchi}}, \bibinfo {author} {\bibfnamefont {L.}~\bibnamefont {Lucchesi}},
  \bibinfo {author} {\bibfnamefont {F.}~\bibnamefont {Taddei}}, \bibinfo
  {author} {\bibfnamefont {G.}~\bibnamefont {Iannaccone}}, \bibinfo {author}
  {\bibfnamefont {P.}~\bibnamefont {Jarillo-Herrero}}, \bibinfo {author}
  {\bibfnamefont {C.}~\bibnamefont {Felser}}, \bibinfo {author} {\bibfnamefont
  {F.~H.}\ \bibnamefont {Koppens}},\ and\ \bibinfo {author} {\bibfnamefont
  {M.}~\bibnamefont {Polini}},\ }\bibfield  {title} {\bibinfo {title}
  {{Chirality-induced spin polarization in twisted transition metal
  dichalcogenides}},\ }\href {https://doi.org/10.1016/j.newton.2025.100013}
  {\bibfield  {journal} {\bibinfo  {journal} {Newton}\ }\textbf {\bibinfo
  {volume} {1}},\ \bibinfo {pages} {100013} (\bibinfo {year}
  {2025})}\BibitemShut {NoStop}%
\bibitem [{\citenamefont {Frank}\ \emph {et~al.}(2024)\citenamefont {Frank},
  \citenamefont {Junior}, \citenamefont {Zollner},\ and\ \citenamefont
  {Fabian}}]{Frank2024}%
  \BibitemOpen
  \bibfield  {author} {\bibinfo {author} {\bibfnamefont {T.}~\bibnamefont
  {Frank}}, \bibinfo {author} {\bibfnamefont {P.~E.~F.}\ \bibnamefont
  {Junior}}, \bibinfo {author} {\bibfnamefont {K.}~\bibnamefont {Zollner}},\
  and\ \bibinfo {author} {\bibfnamefont {J.}~\bibnamefont {Fabian}},\
  }\bibfield  {title} {\bibinfo {title} {{Emergence of radial Rashba spin-orbit
  fields in twisted van der Waals heterostructures}},\ }\href
  {https://doi.org/10.1103/PhysRevB.109.L241403} {\bibfield  {journal}
  {\bibinfo  {journal} {Phys. Rev. B}\ }\textbf {\bibinfo {volume} {109}},\
  \bibinfo {pages} {L241403} (\bibinfo {year} {2024})}\BibitemShut {NoStop}%
\bibitem [{\citenamefont {Kang}\ \emph {et~al.}(2024)\citenamefont {Kang},
  \citenamefont {Barth}, \citenamefont {Costa}, \citenamefont {Garcia-Ruiz},
  \citenamefont {Mreńca-Kolasińska}, \citenamefont {Liu},\ and\ \citenamefont
  {Kochan}}]{Kang2024}%
  \BibitemOpen
  \bibfield  {author} {\bibinfo {author} {\bibfnamefont {W.-H.}\ \bibnamefont
  {Kang}}, \bibinfo {author} {\bibfnamefont {M.}~\bibnamefont {Barth}},
  \bibinfo {author} {\bibfnamefont {A.}~\bibnamefont {Costa}}, \bibinfo
  {author} {\bibfnamefont {A.}~\bibnamefont {Garcia-Ruiz}}, \bibinfo {author}
  {\bibfnamefont {A.}~\bibnamefont {Mreńca-Kolasińska}}, \bibinfo {author}
  {\bibfnamefont {M.-H.}\ \bibnamefont {Liu}},\ and\ \bibinfo {author}
  {\bibfnamefont {D.}~\bibnamefont {Kochan}},\ }\bibfield  {title} {\bibinfo
  {title} {{Magnetotransport and Spin-Relaxation Signatures of the Radial
  Rashba and Dresselhaus Spin-Orbit Coupling in Proximitized Graphene}},\
  }\href {https://doi.org/10.1103/PhysRevLett.133.216201} {\bibfield  {journal}
  {\bibinfo  {journal} {Phys. Rev. Lett.}\ }\textbf {\bibinfo {volume} {133}},\
  \bibinfo {pages} {216201} (\bibinfo {year} {2024})}\BibitemShut {NoStop}%
\bibitem [{\citenamefont {Costa}\ and\ \citenamefont
  {Fabian}(2025)}]{Costa2025}%
  \BibitemOpen
  \bibfield  {author} {\bibinfo {author} {\bibfnamefont {A.}~\bibnamefont
  {Costa}}\ and\ \bibinfo {author} {\bibfnamefont {J.}~\bibnamefont {Fabian}},\
  }\bibfield  {title} {\bibinfo {title} {{Transport signatures of radial Rashba
  spin-orbit coupling at ferromagnet/superconductor interfaces}},\ }\href
  {https://doi.org/10.1103/PhysRevB.111.054512} {\bibfield  {journal} {\bibinfo
   {journal} {Phys. Rev. B}\ }\textbf {\bibinfo {volume} {111}},\ \bibinfo
  {pages} {054512} (\bibinfo {year} {2025})}\BibitemShut {NoStop}%
\bibitem [{\citenamefont {Costa}\ \emph {et~al.}(2025)\citenamefont {Costa},
  \citenamefont {Kanehira}, \citenamefont {Matsueda},\ and\ \citenamefont
  {Fabian}}]{Costa2025a}%
  \BibitemOpen
  \bibfield  {author} {\bibinfo {author} {\bibfnamefont {A.}~\bibnamefont
  {Costa}}, \bibinfo {author} {\bibfnamefont {O.}~\bibnamefont {Kanehira}},
  \bibinfo {author} {\bibfnamefont {H.}~\bibnamefont {Matsueda}},\ and\
  \bibinfo {author} {\bibfnamefont {J.}~\bibnamefont {Fabian}},\ }\bibfield
  {title} {\bibinfo {title} {{Unconventional Josephson supercurrent diode
  effect induced by chiral spin-orbit coupling}},\ }\href
  {https://doi.org/10.1103/PhysRevB.111.L140506} {\bibfield  {journal}
  {\bibinfo  {journal} {Phys. Rev. B}\ }\textbf {\bibinfo {volume} {111}},\
  \bibinfo {pages} {L140506} (\bibinfo {year} {2025})}\BibitemShut {NoStop}%
\bibitem [{\citenamefont {Naimer}\ \emph {et~al.}(2026)\citenamefont {Naimer},
  \citenamefont {Faria~Junior}, \citenamefont {Zollner},\ and\ \citenamefont
  {Fabian}}]{Naimer2026}%
  \BibitemOpen
  \bibfield  {author} {\bibinfo {author} {\bibfnamefont {T.}~\bibnamefont
  {Naimer}}, \bibinfo {author} {\bibfnamefont {P.~E.}\ \bibnamefont
  {Faria~Junior}}, \bibinfo {author} {\bibfnamefont {K.}~\bibnamefont
  {Zollner}},\ and\ \bibinfo {author} {\bibfnamefont {J.}~\bibnamefont
  {Fabian}},\ }\bibfield  {title} {\bibinfo {title} {{Radial Rashba spin-orbit
  fields in commensurate twisted transition metal dichalcogenide bilayers}},\
  }\href {https://doi.org/10.1103/jyfh-q2r7} {\bibfield  {journal} {\bibinfo
  {journal} {Phys. Rev. B}\ }\textbf {\bibinfo {volume} {113}},\ \bibinfo
  {pages} {045417} (\bibinfo {year} {2026})}\BibitemShut {NoStop}%
\bibitem [{\citenamefont {Naimer}\ and\ \citenamefont
  {Fabian}(2026)}]{Naimer2026arXiv}%
  \BibitemOpen
  \bibfield  {author} {\bibinfo {author} {\bibfnamefont {T.}~\bibnamefont
  {Naimer}}\ and\ \bibinfo {author} {\bibfnamefont {J.}~\bibnamefont
  {Fabian}},\ }\href {https://arxiv.org/abs/2610.25190} {\bibinfo {title}
  {{Unconventional spin momentum locking and topological domains in twisted
  slabs of topological insulator Bi$_2$Te$_3$}}} (\bibinfo {year} {2026}),\
  \Eprint {https://arxiv.org/abs/2610.25190} {arXiv:2610.25190
  [cond-mat.mes-hall]} \BibitemShut {NoStop}%
\bibitem [{\citenamefont {De~Gennes}(1989)}]{DeGennes1989}%
  \BibitemOpen
  \bibfield  {author} {\bibinfo {author} {\bibfnamefont {P.~G.}\ \bibnamefont
  {De~Gennes}},\ }\href@noop {} {\emph {\bibinfo {title} {{Superconductivity of
  Metals and Alloys}}}}\ (\bibinfo  {publisher} {Addison Wesley, Redwood
  City},\ \bibinfo {year} {1989})\BibitemShut {NoStop}%
\bibitem [{\citenamefont {Meijer}\ \emph {et~al.}(2002)\citenamefont {Meijer},
  \citenamefont {Morpurgo},\ and\ \citenamefont {Klapwijk}}]{Meijer2002}%
  \BibitemOpen
  \bibfield  {author} {\bibinfo {author} {\bibfnamefont {F.~E.}\ \bibnamefont
  {Meijer}}, \bibinfo {author} {\bibfnamefont {A.~F.}\ \bibnamefont
  {Morpurgo}},\ and\ \bibinfo {author} {\bibfnamefont {T.~M.}\ \bibnamefont
  {Klapwijk}},\ }\bibfield  {title} {\bibinfo {title} {{One-dimensional ring in
  the presence of Rashba spin-orbit interaction: Derivation of the correct
  Hamiltonian}},\ }\href {https://doi.org/10.1103/PhysRevB.66.033107}
  {\bibfield  {journal} {\bibinfo  {journal} {Phys. Rev. B}\ }\textbf {\bibinfo
  {volume} {66}},\ \bibinfo {pages} {033107} (\bibinfo {year}
  {2002})}\BibitemShut {NoStop}%
\bibitem [{\citenamefont {Beenakker}(1997)}]{Beenakker1997}%
  \BibitemOpen
  \bibfield  {author} {\bibinfo {author} {\bibfnamefont {C.~W.~J.}\
  \bibnamefont {Beenakker}},\ }\bibfield  {title} {\bibinfo {title}
  {{Random-matrix theory of quantum transport}},\ }\href
  {http://link.aps.org/doi/10.1103/RevModPhys.69.731} {\bibfield  {journal}
  {\bibinfo  {journal} {Rev. Mod. Phys.}\ }\textbf {\bibinfo {volume} {69}},\
  \bibinfo {pages} {731} (\bibinfo {year} {1997})}\BibitemShut {NoStop}%
\bibitem [{\citenamefont {Blonder}\ \emph {et~al.}(1982)\citenamefont
  {Blonder}, \citenamefont {Tinkham},\ and\ \citenamefont
  {Klapwijk}}]{Blonder1982}%
  \BibitemOpen
  \bibfield  {author} {\bibinfo {author} {\bibfnamefont {G.~E.}\ \bibnamefont
  {Blonder}}, \bibinfo {author} {\bibfnamefont {M.}~\bibnamefont {Tinkham}},\
  and\ \bibinfo {author} {\bibfnamefont {T.~M.}\ \bibnamefont {Klapwijk}},\
  }\bibfield  {title} {\bibinfo {title} {{Transition from metallic to tunneling
  regimes in superconducting microconstrictions: Excess current, charge
  imbalance, and supercurrent conversion}},\ }\href
  {https://doi.org/10.1103/PhysRevB.25.4515} {\bibfield  {journal} {\bibinfo
  {journal} {Phys. Rev. B}\ }\textbf {\bibinfo {volume} {25}},\ \bibinfo
  {pages} {4515} (\bibinfo {year} {1982})}\BibitemShut {NoStop}%
\bibitem [{Note2()}]{Note2}%
  \BibitemOpen
  \bibinfo {note} {Note that the chiral SOC term $ \propto \protect \hat {k}_z
  \protect \hat {\sigma }_z $ in the BdG Hamiltonian, Eq.~(\ref {eq:BdG}), does
  not couple spin to the in-plane momentum $ \protect \mathbf {k}_\parallel =
  [k_x , k_y , 0]^\top $. The conductance is therefore invariant under
  rotations of the in-plane magnetization angle~$ \Phi $. Consequently,
  reversing the magnetization direction~$ \protect \hat {\protect \mathbf {m}}
  $ given by the angles $ (\Theta , \Phi =0) $ can be done through going to
  either $ (\pi + \Theta , \Phi =0 ) $ or equivalently $ (\pi - \Theta , \pi +
  \Phi ) $.}\BibitemShut {Stop}%
\bibitem [{\citenamefont {Mart{\'{i}}nez}\ \emph {et~al.}(2020)\citenamefont
  {Mart{\'{i}}nez}, \citenamefont {H{\"{o}}gl}, \citenamefont
  {Gonz{\'{a}}lez-Ruano}, \citenamefont {Cascales}, \citenamefont {Tiusan},
  \citenamefont {Lu}, \citenamefont {Hehn}, \citenamefont {Matos-Abiague},
  \citenamefont {Fabian}, \citenamefont {{\v{Z}}uti{\'{c}}},\ and\
  \citenamefont {Aliev}}]{Martinez2020}%
  \BibitemOpen
  \bibfield  {author} {\bibinfo {author} {\bibfnamefont {I.}~\bibnamefont
  {Mart{\'{i}}nez}}, \bibinfo {author} {\bibfnamefont {P.}~\bibnamefont
  {H{\"{o}}gl}}, \bibinfo {author} {\bibfnamefont {C.}~\bibnamefont
  {Gonz{\'{a}}lez-Ruano}}, \bibinfo {author} {\bibfnamefont {J.~P.}\
  \bibnamefont {Cascales}}, \bibinfo {author} {\bibfnamefont {C.}~\bibnamefont
  {Tiusan}}, \bibinfo {author} {\bibfnamefont {Y.}~\bibnamefont {Lu}}, \bibinfo
  {author} {\bibfnamefont {M.}~\bibnamefont {Hehn}}, \bibinfo {author}
  {\bibfnamefont {A.}~\bibnamefont {Matos-Abiague}}, \bibinfo {author}
  {\bibfnamefont {J.}~\bibnamefont {Fabian}}, \bibinfo {author} {\bibfnamefont
  {I.}~\bibnamefont {{\v{Z}}uti{\'{c}}}},\ and\ \bibinfo {author}
  {\bibfnamefont {F.~G.}\ \bibnamefont {Aliev}},\ }\bibfield  {title} {\bibinfo
  {title} {{Interfacial Spin-Orbit Coupling: A Platform for Superconducting
  Spintronics}},\ }\href {https://doi.org/10.1103/PhysRevApplied.13.014030}
  {\bibfield  {journal} {\bibinfo  {journal} {Phys. Rev. Appl.}\ }\textbf
  {\bibinfo {volume} {13}},\ \bibinfo {pages} {014030} (\bibinfo {year}
  {2020})}\BibitemShut {NoStop}%
\bibitem [{\citenamefont {Bergeret}\ \emph {et~al.}(2005)\citenamefont
  {Bergeret}, \citenamefont {Volkov},\ and\ \citenamefont
  {Efetov}}]{Bergeret2005}%
  \BibitemOpen
  \bibfield  {author} {\bibinfo {author} {\bibfnamefont {F.~S.}\ \bibnamefont
  {Bergeret}}, \bibinfo {author} {\bibfnamefont {A.~F.}\ \bibnamefont
  {Volkov}},\ and\ \bibinfo {author} {\bibfnamefont {K.~B.}\ \bibnamefont
  {Efetov}},\ }\bibfield  {title} {\bibinfo {title} {{Odd triplet
  superconductivity and related phenomena in superconductor-ferromagnet
  structures}},\ }\href {http://link.aps.org/doi/10.1103/RevModPhys.77.1321}
  {\bibfield  {journal} {\bibinfo  {journal} {Rev. Mod. Phys.}\ }\textbf
  {\bibinfo {volume} {77}},\ \bibinfo {pages} {1321} (\bibinfo {year}
  {2005})}\BibitemShut {NoStop}%
\bibitem [{\citenamefont {H{\"{o}}gl}\ \emph {et~al.}(2015)\citenamefont
  {H{\"{o}}gl}, \citenamefont {Matos-Abiague}, \citenamefont
  {{\v{Z}}uti{\'{c}}},\ and\ \citenamefont {Fabian}}]{Hoegl2015}%
  \BibitemOpen
  \bibfield  {author} {\bibinfo {author} {\bibfnamefont {P.}~\bibnamefont
  {H{\"{o}}gl}}, \bibinfo {author} {\bibfnamefont {A.}~\bibnamefont
  {Matos-Abiague}}, \bibinfo {author} {\bibfnamefont {I.}~\bibnamefont
  {{\v{Z}}uti{\'{c}}}},\ and\ \bibinfo {author} {\bibfnamefont
  {J.}~\bibnamefont {Fabian}},\ }\bibfield  {title} {\bibinfo {title}
  {{Magnetoanisotropic Andreev Reflection in Ferromagnet-Superconductor
  Junctions}},\ }\href
  {http://journals.aps.org/prl/abstract/10.1103/PhysRevLett.115.116601}
  {\bibfield  {journal} {\bibinfo  {journal} {Phys. Rev. Lett.}\ }\textbf
  {\bibinfo {volume} {115}},\ \bibinfo {pages} {116601} (\bibinfo {year}
  {2015})}\BibitemShut {NoStop}%
\bibitem [{Hoe(2015)}]{Hoegl2015a}%
  \BibitemOpen
  \href {https://doi.org/10.1103/PhysRevLett.115.159902} {\bibfield  {journal}
  {\bibinfo  {journal} {Phys. Rev. Lett.}\ }\textbf {\bibinfo {volume} {115}},\
  \bibinfo {pages} {159902(E)} (\bibinfo {year} {2015})}\BibitemShut {NoStop}%
\bibitem [{\citenamefont {Amundsen}\ \emph {et~al.}(2024)\citenamefont
  {Amundsen}, \citenamefont {Linder}, \citenamefont {Robinson}, \citenamefont
  {{\ifmmode \check{Z}\else \v{Z}\fi{}}uti{\ifmmode \acute{c}\else
  \'{c}\fi{}}},\ and\ \citenamefont {Banerjee}}]{Amundsen2024}%
  \BibitemOpen
  \bibfield  {author} {\bibinfo {author} {\bibfnamefont {M.}~\bibnamefont
  {Amundsen}}, \bibinfo {author} {\bibfnamefont {J.}~\bibnamefont {Linder}},
  \bibinfo {author} {\bibfnamefont {J.~W.~A.}\ \bibnamefont {Robinson}},
  \bibinfo {author} {\bibfnamefont {I.}~\bibnamefont {{\ifmmode \check{Z}\else
  \v{Z}\fi{}}uti{\ifmmode \acute{c}\else \'{c}\fi{}}}},\ and\ \bibinfo {author}
  {\bibfnamefont {N.}~\bibnamefont {Banerjee}},\ }\bibfield  {title} {\bibinfo
  {title} {{Colloquium: Spin-orbit effects in superconducting hybrid
  structures}},\ }\href {https://doi.org/10.1103/RevModPhys.96.021003}
  {\bibfield  {journal} {\bibinfo  {journal} {Rev. Mod. Phys.}\ }\textbf
  {\bibinfo {volume} {96}},\ \bibinfo {pages} {021003} (\bibinfo {year}
  {2024})}\BibitemShut {NoStop}%
\bibitem [{Note3()}]{Note3}%
  \BibitemOpen
  \bibinfo {note} {See the attached Supplemental~Material, including
  Refs.~\cite
  {Martinez2020,Bozovic2002,*Bozovic2005,Costa2021,Baumgartner2022a,Costa2023,Hoegl2015,*Hoegl2015a,Zutic1999,Zutic2000,*Zutic2000alt,Nakayama2017,Soulen1998},
  for details.}\BibitemShut {Stop}%
\bibitem [{\citenamefont {Bo{\v{z}}ovi{\'{c}}}\ and\ \citenamefont
  {Radovi{\'{c}}}(2002)}]{Bozovic2002}%
  \BibitemOpen
  \bibfield  {author} {\bibinfo {author} {\bibfnamefont {M.}~\bibnamefont
  {Bo{\v{z}}ovi{\'{c}}}}\ and\ \bibinfo {author} {\bibfnamefont
  {Z.}~\bibnamefont {Radovi{\'{c}}}},\ }\bibfield  {title} {\bibinfo {title}
  {{Coherent effects in double-barrier
  ferromagnet/supercon\-ductor/ferro\-magnet junctions}},\ }\href
  {https://doi.org/10.1103/PhysRevB.66.134524} {\bibfield  {journal} {\bibinfo
  {journal} {Phys. Rev. B}\ }\textbf {\bibinfo {volume} {66}},\ \bibinfo
  {pages} {134524} (\bibinfo {year} {2002})}\BibitemShut {NoStop}%
\bibitem [{Boz(2005)}]{Bozovic2005}%
  \BibitemOpen
  \href {https://doi.org/10.1103/PhysRevB.71.229901} {\bibfield  {journal}
  {\bibinfo  {journal} {Phys. Rev. B}\ }\textbf {\bibinfo {volume} {71}},\
  \bibinfo {pages} {229901(E)} (\bibinfo {year} {2005})}\BibitemShut {NoStop}%
\bibitem [{\citenamefont {Costa}\ and\ \citenamefont
  {Fabian}(2021)}]{Costa2021}%
  \BibitemOpen
  \bibfield  {author} {\bibinfo {author} {\bibfnamefont {A.}~\bibnamefont
  {Costa}}\ and\ \bibinfo {author} {\bibfnamefont {J.}~\bibnamefont {Fabian}},\
  }\bibfield  {title} {\bibinfo {title} {{Superconducting triplet pairings and
  anisotropic magnetoresistance effects in
  ferromagnet/superconductor/ferromagnet double-barrier junctions}},\ }\href
  {https://doi.org/10.1103/PhysRevB.104.174504} {\bibfield  {journal} {\bibinfo
   {journal} {Phys. Rev. B}\ }\textbf {\bibinfo {volume} {104}},\ \bibinfo
  {pages} {174504} (\bibinfo {year} {2021})}\BibitemShut {NoStop}%
\bibitem [{\citenamefont {{\v{Z}}uti{\'{c}}}\ and\ \citenamefont
  {Valls}(1999)}]{Zutic1999}%
  \BibitemOpen
  \bibfield  {author} {\bibinfo {author} {\bibfnamefont {I.}~\bibnamefont
  {{\v{Z}}uti{\'{c}}}}\ and\ \bibinfo {author} {\bibfnamefont {O.~T.}\
  \bibnamefont {Valls}},\ }\bibfield  {title} {\bibinfo {title}
  {{Spin-polarized tunneling in ferromagnet/unconventional superconductor
  junctions}},\ }\href {http://link.aps.org/doi/10.1103/PhysRevB.60.6320}
  {\bibfield  {journal} {\bibinfo  {journal} {Phys. Rev. B}\ }\textbf {\bibinfo
  {volume} {60}},\ \bibinfo {pages} {6320} (\bibinfo {year}
  {1999})}\BibitemShut {NoStop}%
\bibitem [{\citenamefont {{\v{Z}}uti{\'{c}}}\ and\ \citenamefont
  {Valls}(2000)}]{Zutic2000}%
  \BibitemOpen
  \bibfield  {author} {\bibinfo {author} {\bibfnamefont {I.}~\bibnamefont
  {{\v{Z}}uti{\'{c}}}}\ and\ \bibinfo {author} {\bibfnamefont {O.~T.}\
  \bibnamefont {Valls}},\ }\bibfield  {title} {\bibinfo {title} {{Tunneling
  spectroscopy for ferromagnet/superconductor junctions}},\ }\href
  {http://link.aps.org/doi/10.1103/PhysRevB.61.1555} {\bibfield  {journal}
  {\bibinfo  {journal} {Phys. Rev. B}\ }\textbf {\bibinfo {volume} {61}},\
  \bibinfo {pages} {1555} (\bibinfo {year} {2000})}\BibitemShut {NoStop}%
\bibitem [{Zut(2000)}]{Zutic2000alt}%
  \BibitemOpen
  \href {https://doi.org/10.1103/PhysRevB.61.14845.2} {\bibfield  {journal}
  {\bibinfo  {journal} {Phys. Rev. B}\ }\textbf {\bibinfo {volume} {61}},\
  \bibinfo {pages} {14845(E)} (\bibinfo {year} {2000})}\BibitemShut {NoStop}%
\bibitem [{\citenamefont {Aleiner}\ and\ \citenamefont
  {Fal'ko}(2001)}]{Aleiner2001}%
  \BibitemOpen
  \bibfield  {author} {\bibinfo {author} {\bibfnamefont {I.~L.}\ \bibnamefont
  {Aleiner}}\ and\ \bibinfo {author} {\bibfnamefont {V.~I.}\ \bibnamefont
  {Fal'ko}},\ }\bibfield  {title} {\bibinfo {title} {{Spin-Orbit Coupling
  Effects on Quantum Transport in Lateral Semiconductor Dots}},\ }\href
  {https://doi.org/10.1103/PhysRevLett.87.256801} {\bibfield  {journal}
  {\bibinfo  {journal} {Phys. Rev. Lett.}\ }\textbf {\bibinfo {volume} {87}},\
  \bibinfo {pages} {256801} (\bibinfo {year} {2001})}\BibitemShut {NoStop}%
\bibitem [{\citenamefont {Aleiner}\ and\ \citenamefont
  {Fal'ko}(2002)}]{Aleiner2001Erratum}%
  \BibitemOpen
  \bibfield  {author} {\bibinfo {author} {\bibfnamefont {I.~L.}\ \bibnamefont
  {Aleiner}}\ and\ \bibinfo {author} {\bibfnamefont {V.~I.}\ \bibnamefont
  {Fal'ko}},\ }\bibfield  {title} {\bibinfo {title} {{Erratum: Spin-Orbit
  Coupling Effects on Quantum Transport in Lateral Semiconductor Dots [Phys.
  Rev. Lett.PRLTAO0031-9007 87, 256801 (2001)]}},\ }\href
  {https://doi.org/10.1103/PhysRevLett.89.079902} {\bibfield  {journal}
  {\bibinfo  {journal} {Phys. Rev. Lett.}\ }\textbf {\bibinfo {volume} {89}},\
  \bibinfo {pages} {079902} (\bibinfo {year} {2002})}\BibitemShut {NoStop}%
\bibitem [{\citenamefont {Stano}\ and\ \citenamefont
  {Fabian}(2005)}]{Stano2005}%
  \BibitemOpen
  \bibfield  {author} {\bibinfo {author} {\bibfnamefont {P.}~\bibnamefont
  {Stano}}\ and\ \bibinfo {author} {\bibfnamefont {J.}~\bibnamefont {Fabian}},\
  }\bibfield  {title} {\bibinfo {title} {{Spin-orbit effects in single-electron
  states in coupled quantum dots}},\ }\href
  {https://doi.org/10.1103/PhysRevB.72.155410} {\bibfield  {journal} {\bibinfo
  {journal} {Phys. Rev. B}\ }\textbf {\bibinfo {volume} {72}},\ \bibinfo
  {pages} {155410} (\bibinfo {year} {2005})}\BibitemShut {NoStop}%
\bibitem [{\citenamefont {Bergeret}\ \emph {et~al.}(2001)\citenamefont
  {Bergeret}, \citenamefont {Volkov},\ and\ \citenamefont
  {Efetov}}]{Bergeret2001a}%
  \BibitemOpen
  \bibfield  {author} {\bibinfo {author} {\bibfnamefont {F.~S.}\ \bibnamefont
  {Bergeret}}, \bibinfo {author} {\bibfnamefont {A.~F.}\ \bibnamefont
  {Volkov}},\ and\ \bibinfo {author} {\bibfnamefont {K.~B.}\ \bibnamefont
  {Efetov}},\ }\bibfield  {title} {\bibinfo {title} {{Josephson current in
  superconductor-ferromagnet structures with a nonhomogeneous magnetization}},\
  }\href {https://doi.org/10.1103/PhysRevB.64.134506} {\bibfield  {journal}
  {\bibinfo  {journal} {Phys. Rev. B}\ }\textbf {\bibinfo {volume} {64}},\
  \bibinfo {pages} {134506} (\bibinfo {year} {2001})}\BibitemShut {NoStop}%
\bibitem [{\citenamefont {Volkov}\ \emph {et~al.}(2003)\citenamefont {Volkov},
  \citenamefont {Bergeret},\ and\ \citenamefont {Efetov}}]{Volkov2003}%
  \BibitemOpen
  \bibfield  {author} {\bibinfo {author} {\bibfnamefont {A.~F.}\ \bibnamefont
  {Volkov}}, \bibinfo {author} {\bibfnamefont {F.~S.}\ \bibnamefont
  {Bergeret}},\ and\ \bibinfo {author} {\bibfnamefont {K.~B.}\ \bibnamefont
  {Efetov}},\ }\bibfield  {title} {\bibinfo {title} {{Odd Triplet
  Superconductivity in Superconductor-Ferromagnet Multilayered Structures}},\
  }\href {http://link.aps.org/doi/10.1103/PhysRevLett.90.117006} {\bibfield
  {journal} {\bibinfo  {journal} {Phys. Rev. Lett.}\ }\textbf {\bibinfo
  {volume} {90}},\ \bibinfo {pages} {117006} (\bibinfo {year}
  {2003})}\BibitemShut {NoStop}%
\bibitem [{\citenamefont {Houzet}\ and\ \citenamefont
  {Buzdin}(2007)}]{Houzet2007}%
  \BibitemOpen
  \bibfield  {author} {\bibinfo {author} {\bibfnamefont {M.}~\bibnamefont
  {Houzet}}\ and\ \bibinfo {author} {\bibfnamefont {A.~I.}\ \bibnamefont
  {Buzdin}},\ }\bibfield  {title} {\bibinfo {title} {{Long range triplet
  Josephson effect through a ferromagnetic trilayer}},\ }\href
  {https://doi.org/10.1103/PhysRevB.76.060504} {\bibfield  {journal} {\bibinfo
  {journal} {Phys. Rev. B}\ }\textbf {\bibinfo {volume} {76}},\ \bibinfo
  {pages} {060504(R)} (\bibinfo {year} {2007})}\BibitemShut {NoStop}%
\bibitem [{\citenamefont {Braunecker}\ \emph {et~al.}(2010)\citenamefont
  {Braunecker}, \citenamefont {Japaridze}, \citenamefont {Klinovaja},\ and\
  \citenamefont {Loss}}]{Braunecker2010}%
  \BibitemOpen
  \bibfield  {author} {\bibinfo {author} {\bibfnamefont {B.}~\bibnamefont
  {Braunecker}}, \bibinfo {author} {\bibfnamefont {G.~I.}\ \bibnamefont
  {Japaridze}}, \bibinfo {author} {\bibfnamefont {J.}~\bibnamefont
  {Klinovaja}},\ and\ \bibinfo {author} {\bibfnamefont {D.}~\bibnamefont
  {Loss}},\ }\bibfield  {title} {\bibinfo {title} {{Spin-selective Peierls
  transition in interacting one-dimensional conductors with spin-orbit
  interaction}},\ }\href {https://doi.org/10.1103/PhysRevB.82.045127}
  {\bibfield  {journal} {\bibinfo  {journal} {Phys. Rev. B}\ }\textbf {\bibinfo
  {volume} {82}},\ \bibinfo {pages} {045127} (\bibinfo {year}
  {2010})}\BibitemShut {NoStop}%
\bibitem [{\citenamefont {Kulagina}\ and\ \citenamefont
  {Linder}(2014)}]{Kulagina2014}%
  \BibitemOpen
  \bibfield  {author} {\bibinfo {author} {\bibfnamefont {I.}~\bibnamefont
  {Kulagina}}\ and\ \bibinfo {author} {\bibfnamefont {J.}~\bibnamefont
  {Linder}},\ }\bibfield  {title} {\bibinfo {title} {{Spin supercurrent,
  magnetization dynamics, and $\varphi$-state in spin-textured Josephson
  junctions}},\ }\href {https://doi.org/10.1103/PhysRevB.90.054504} {\bibfield
  {journal} {\bibinfo  {journal} {Phys. Rev. B}\ }\textbf {\bibinfo {volume}
  {90}},\ \bibinfo {pages} {054504} (\bibinfo {year} {2014})}\BibitemShut
  {NoStop}%
\bibitem [{\citenamefont {Silaev}\ \emph {et~al.}(2017)\citenamefont {Silaev},
  \citenamefont {Tokatly},\ and\ \citenamefont {Bergeret}}]{Silaev2017}%
  \BibitemOpen
  \bibfield  {author} {\bibinfo {author} {\bibfnamefont {M.~A.}\ \bibnamefont
  {Silaev}}, \bibinfo {author} {\bibfnamefont {I.~V.}\ \bibnamefont
  {Tokatly}},\ and\ \bibinfo {author} {\bibfnamefont {F.~S.}\ \bibnamefont
  {Bergeret}},\ }\bibfield  {title} {\bibinfo {title} {{Anomalous current in
  diffusive ferromagnetic Josephson junctions}},\ }\href
  {https://doi.org/10.1103/PhysRevB.95.184508} {\bibfield  {journal} {\bibinfo
  {journal} {Phys. Rev. B}\ }\textbf {\bibinfo {volume} {95}},\ \bibinfo
  {pages} {184508} (\bibinfo {year} {2017})}\BibitemShut {NoStop}%
\bibitem [{\citenamefont {Spuri}\ \emph {et~al.}(2024)\citenamefont {Spuri},
  \citenamefont {Nikoli{\ifmmode \acute{c}\else \'{c}\fi{}}}, \citenamefont
  {Chakraborty}, \citenamefont {Klang}, \citenamefont {Alpern}, \citenamefont
  {Millo}, \citenamefont {Steinberg}, \citenamefont {Belzig}, \citenamefont
  {Scheer},\ and\ \citenamefont {Di~Bernardo}}]{Spuri2024}%
  \BibitemOpen
  \bibfield  {author} {\bibinfo {author} {\bibfnamefont {A.}~\bibnamefont
  {Spuri}}, \bibinfo {author} {\bibfnamefont {D.}~\bibnamefont {Nikoli{\ifmmode
  \acute{c}\else \'{c}\fi{}}}}, \bibinfo {author} {\bibfnamefont
  {S.}~\bibnamefont {Chakraborty}}, \bibinfo {author} {\bibfnamefont
  {M.}~\bibnamefont {Klang}}, \bibinfo {author} {\bibfnamefont
  {H.}~\bibnamefont {Alpern}}, \bibinfo {author} {\bibfnamefont
  {O.}~\bibnamefont {Millo}}, \bibinfo {author} {\bibfnamefont
  {H.}~\bibnamefont {Steinberg}}, \bibinfo {author} {\bibfnamefont
  {W.}~\bibnamefont {Belzig}}, \bibinfo {author} {\bibfnamefont
  {E.}~\bibnamefont {Scheer}},\ and\ \bibinfo {author} {\bibfnamefont
  {A.}~\bibnamefont {Di~Bernardo}},\ }\bibfield  {title} {\bibinfo {title}
  {{Signature of long-ranged spin triplets across a two-dimensional
  superconductor/helimagnet van der Waals interface}},\ }\href
  {https://doi.org/10.1103/PhysRevResearch.6.L012046} {\bibfield  {journal}
  {\bibinfo  {journal} {Phys. Rev. Res.}\ }\textbf {\bibinfo {volume} {6}},\
  \bibinfo {pages} {L012046} (\bibinfo {year} {2024})}\BibitemShut {NoStop}%
\bibitem [{\citenamefont {Nikoli{\ifmmode \acute{c}\else \'{c}\fi{}}}\ \emph
  {et~al.}(2025)\citenamefont {Nikoli{\ifmmode \acute{c}\else \'{c}\fi{}}},
  \citenamefont {Schulz}, \citenamefont {Buzdin},\ and\ \citenamefont
  {Eschrig}}]{Nikolic2025}%
  \BibitemOpen
  \bibfield  {author} {\bibinfo {author} {\bibfnamefont {D.}~\bibnamefont
  {Nikoli{\ifmmode \acute{c}\else \'{c}\fi{}}}}, \bibinfo {author}
  {\bibfnamefont {N.~L.}\ \bibnamefont {Schulz}}, \bibinfo {author}
  {\bibfnamefont {A.~I.}\ \bibnamefont {Buzdin}},\ and\ \bibinfo {author}
  {\bibfnamefont {M.}~\bibnamefont {Eschrig}},\ }\bibfield  {title} {\bibinfo
  {title} {{Spin-resolved Josephson diode effect through strongly
  spin-polarized conical magnets}},\ }\href {https://doi.org/10.1103/35ss-brd7}
  {\bibfield  {journal} {\bibinfo  {journal} {Phys. Rev. B}\ }\textbf {\bibinfo
  {volume} {112}},\ \bibinfo {pages} {224507} (\bibinfo {year}
  {2025})}\BibitemShut {NoStop}%
\bibitem [{\citenamefont {Baumgartner}\ \emph {et~al.}(2022)\citenamefont
  {Baumgartner}, \citenamefont {Fuchs}, \citenamefont {Costa}, \citenamefont
  {Reinhardt}, \citenamefont {Gronin}, \citenamefont {Gardner}, \citenamefont
  {Lindemann}, \citenamefont {Manfra}, \citenamefont {{Faria Junior}},
  \citenamefont {Kochan}, \citenamefont {Fabian}, \citenamefont {Paradiso},\
  and\ \citenamefont {Strunk}}]{Baumgartner2022a}%
  \BibitemOpen
  \bibfield  {author} {\bibinfo {author} {\bibfnamefont {C.}~\bibnamefont
  {Baumgartner}}, \bibinfo {author} {\bibfnamefont {L.}~\bibnamefont {Fuchs}},
  \bibinfo {author} {\bibfnamefont {A.}~\bibnamefont {Costa}}, \bibinfo
  {author} {\bibfnamefont {S.}~\bibnamefont {Reinhardt}}, \bibinfo {author}
  {\bibfnamefont {S.}~\bibnamefont {Gronin}}, \bibinfo {author} {\bibfnamefont
  {G.~C.}\ \bibnamefont {Gardner}}, \bibinfo {author} {\bibfnamefont
  {T.}~\bibnamefont {Lindemann}}, \bibinfo {author} {\bibfnamefont {M.~J.}\
  \bibnamefont {Manfra}}, \bibinfo {author} {\bibfnamefont {P.~E.}\
  \bibnamefont {{Faria Junior}}}, \bibinfo {author} {\bibfnamefont
  {D.}~\bibnamefont {Kochan}}, \bibinfo {author} {\bibfnamefont
  {J.}~\bibnamefont {Fabian}}, \bibinfo {author} {\bibfnamefont
  {N.}~\bibnamefont {Paradiso}},\ and\ \bibinfo {author} {\bibfnamefont
  {C.}~\bibnamefont {Strunk}},\ }\bibfield  {title} {\bibinfo {title}
  {{Supercurrent rectification and magnetochiral effects in symmetric Josephson
  junctions}},\ }\href {https://doi.org/10.1038/s41565-021-01009-9} {\bibfield
  {journal} {\bibinfo  {journal} {Nat. Nanotechnol.}\ }\textbf {\bibinfo
  {volume} {17}},\ \bibinfo {pages} {39} (\bibinfo {year} {2022})}\BibitemShut
  {NoStop}%
\bibitem [{\citenamefont {Costa}\ \emph {et~al.}(2023)\citenamefont {Costa},
  \citenamefont {Baumgartner}, \citenamefont {Reinhardt}, \citenamefont
  {Berger}, \citenamefont {Gronin}, \citenamefont {Gardner}, \citenamefont
  {Lindemann}, \citenamefont {Manfra}, \citenamefont {Fabian}, \citenamefont
  {Kochan}, \citenamefont {Paradiso},\ and\ \citenamefont
  {Strunk}}]{Costa2023}%
  \BibitemOpen
  \bibfield  {author} {\bibinfo {author} {\bibfnamefont {A.}~\bibnamefont
  {Costa}}, \bibinfo {author} {\bibfnamefont {C.}~\bibnamefont {Baumgartner}},
  \bibinfo {author} {\bibfnamefont {S.}~\bibnamefont {Reinhardt}}, \bibinfo
  {author} {\bibfnamefont {J.}~\bibnamefont {Berger}}, \bibinfo {author}
  {\bibfnamefont {S.}~\bibnamefont {Gronin}}, \bibinfo {author} {\bibfnamefont
  {G.~C.}\ \bibnamefont {Gardner}}, \bibinfo {author} {\bibfnamefont
  {T.}~\bibnamefont {Lindemann}}, \bibinfo {author} {\bibfnamefont {M.~J.}\
  \bibnamefont {Manfra}}, \bibinfo {author} {\bibfnamefont {J.}~\bibnamefont
  {Fabian}}, \bibinfo {author} {\bibfnamefont {D.}~\bibnamefont {Kochan}},
  \bibinfo {author} {\bibfnamefont {N.}~\bibnamefont {Paradiso}},\ and\
  \bibinfo {author} {\bibfnamefont {C.}~\bibnamefont {Strunk}},\ }\bibfield
  {title} {\bibinfo {title} {{Sign reversal of the Josephson inductance
  magnetochiral anisotropy and 0–$\pi$-like transitions in supercurrent
  diodes}},\ }\href {https://doi.org/10.1038/s41565-023-01451-x} {\bibfield
  {journal} {\bibinfo  {journal} {Nat. Nanotechnol.}\ }\textbf {\bibinfo
  {volume} {18}},\ \bibinfo {pages} {1266} (\bibinfo {year}
  {2023})}\BibitemShut {NoStop}%
\bibitem [{\citenamefont {{Soulen Jr.}}(1998)}]{Soulen1998}%
  \BibitemOpen
  \bibfield  {author} {\bibinfo {author} {\bibfnamefont {R.~J.}\ \bibnamefont
  {{Soulen Jr.}}},\ }\bibfield  {title} {\bibinfo {title} {{Measuring the Spin
  Polarization of a Metal with a Superconducting Point Contact}},\ }\href
  {https://doi.org/10.1126/science.282.5386.85} {\bibfield  {journal} {\bibinfo
   {journal} {Science}\ }\textbf {\bibinfo {volume} {282}},\ \bibinfo {pages}
  {85} (\bibinfo {year} {1998})}\BibitemShut {NoStop}%
\end{thebibliography}%

    \onecolumngrid
    \newpage
    

\section*{Supplementary material}

# SUPPLEMENTAL MATERIAL

# Superconducting SCISS effect: Hidden nonreciprocity in chiral ferromagnet/superconductor junctions


Andreas Costa[1,*] and Jaroslav Fabian[1,2]

[1] *Institute for Theoretical Physics, University of Regensburg, 93040 Regensburg, Germany*
[2] *Halle-Berlin-Regensburg Cluster of Excellence CCE, University of Regensburg, 93040 Regensburg, Germany*



In this Supplemental Material, we analyze the parameter dependencies of the superconducting SCISS effect on the spin polarizations of the left F electrode and the $F'$ tunneling region, on the length of the $F'$ tunneling region, and on the interfacial transparencies and Fermi-wave-vector mismatch. Furthermore, we briefly explore the most interesting characteristics of the conductance at subgap bias voltages—where the superconducting SCISS nonreciprocity vanishes due to the symmetries of the Andreev reflection (AR) process as we explain in the main text—including the magnetoanisotropic Andreev reflection (MAAR) and generation of triplet Cooper pairs through spin-flip ARs.


## CONTENTS




[*] Corresponding author: andreas.costa@physik.uni-regensburg.de

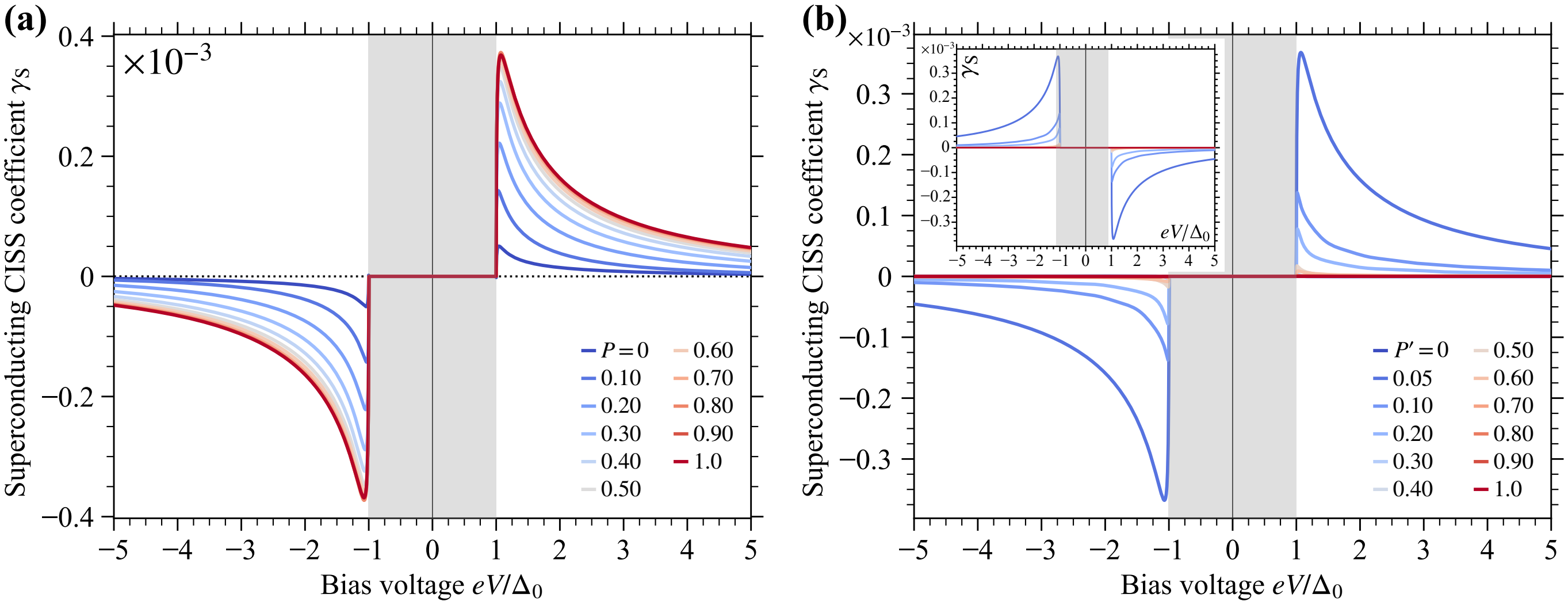


FIG. S1. (a) Calculated SCISS coefficients $\gamma_S(V) = \big(G(V, -\hat{\mathbf{m}}) - G(V, \hat{\mathbf{m}})\big)/G_0$ vs bias $V$ for the weak F$'$ spin polarization $P' = 0.05$ and various indicated spin polarizations $P$ in the left F electrode; the magnetization direction $\hat{\mathbf{m}}$ is tilted by the angle $\Theta = \pi/4$ with respect to the perpendicular out-of-plane direction. Other parameters are $k_F d = 32$, $\alpha k_F = 0.1\mu$ (or equivalently, $\lambda_\alpha = 0.05$), $Z = 0.25$, and $V_0 = 0$. (b) Same as in (a) keeping the spin polarization of the F electrode constant at $P = 0.70$ (iron) while varying the F$'$ spin polarization $P'$ as indicated. The inset shows $\gamma_S$ obtained when reversing the chirality of the F$'$ region (through reversing the sign of $\alpha$); as we mention in the main text and expect from our qualitative arguments (band skewness), opposite chirality reverses the sign of the SCISS nonreciprocity similar to reversing $\hat{\mathbf{m}}$.

## I. SCISS EFFECT: DEPENDENCE ON THE SPIN POLARIZATIONS OF THE LEFT F ELECTRODE AND THE F$'$ TUNNELING REGION

In Fig. 3(b) of the main text, we illustrate the dependence of the SCISS coefficient $\gamma_S$ on the applied bias voltage $V$ for a magnetization tilted by the angle $\Theta = \pi/4$ ($\Phi = 0$) keeping the spin polarization $P = 0.25$ of the left F electrode constant while the spin polarization of the F$'$ tunneling region is gradually increased from $P' = 0$ to $P' = P = 0.25$. As the SCISS effect is crucially connected to the microscopic skewness of the low-energy band structure inside F$'$ when the tilted magnetization couples to the chiral SOC (cf. Fig. 2 in the main text), the effect disappears when the F$'$ tunneling region is nonmagnetic ($P' = 0$) and requires a finite $P'$ to be observed. Interestingly, $\gamma_S$ becomes maximal already at a rather small F$'$ spin polarization of $P' = 0.05$, which is sufficient to skew the electron (hole) bands around their energy minima (maxima) while still allowing for the largest contribution of spin-flip quasiparticle transmissions [cf. Fig. 3(a) in the main text]; further increasing $P'$ towards $P' = P$ suppresses spin-flip transmissions and favors spin-conserving processes instead, which means that though the transmitted quasiparticles will still feel the skewed bands in energy, the anisotropically mixed spin contents of the bands will no longer produce an additional contribution to the magnetization nonreciprocity; as a result, $\gamma_S$ will be strongly suppressed at $P' \to P$, as shown in Fig. 3(b) of the main text.

To elaborate on the role of the spin polarization $P$ of the left F electrode, we present $\gamma_S$ for the same parameters as in Fig. 3 of the main text (i.e., $k_F d = 32$, $\alpha k_F = 0.1\mu$, $Z = 0.25$, and $V_0 = 0$) in Fig. S1(a), increasing now $P$ from $P = 0$ (nonmagnetic left electrode) to $P = 1.0$ (half-metallic left electrode) while we set $P' = 0.05$ inside the F$'$ tunneling region (i.e., the value that results in the largest SCISS effect in Fig. 3 of the main text). As expected from our physical picture behind the nonreciprocal transport (band skewness in F$'$), the appearance of the SCISS effect does not necessarily involve the magnetic character of the left F electrode, explaining that we obtain a finite $\gamma_S$ even when the left junction electrode is nonmagnetic ($P = 0$). However, having a finite magnetic exchange also in F induces a larger spin-flip contribution of transmitted quasiparticles and can thereby boost $\gamma_S$ by a factor of 8 when going from $P = 0$ to $P = 1.0$ for our parameters; we obtain the largest $\gamma_S$ again when the mismatch between $P' = 0.05$ and $P = 1.0$ is largest (which suppresses spin-conserving and favors spin-flip transmissions).

Figure S1(b) shows $\gamma_S$ for a full sweep of $P'$ from $P' = 0$ to $P' = 1.0$, keeping the spin polarization $P = 0.70$ in the left electrode (corresponding to iron) constant; these results extend those shown in Fig. 3(b) of the main text to the full $P'$ range and to another value of $P$ (recall that we use $P = 0.25$ in the main text) to emphasize their generality. The maximal $\gamma_S$ appears again for $P' = 0.05$ (large mismatch between $P'$ and $P = 0.70$), while the SCISS effect is substantially suppressed when $P' \to P$ such that spin-flip transmissions become unfavorable; the SCISS effect disappears when the tunneling region is half-metallic and quasiparticle transmissions are strongly suppressed. Note that $\gamma_S$ reaches its maximum always at energies slightly above the superconducting gap $\Delta_0$ and finally vanishes when the junction recovers its normal-conducting state at $eV \gg \Delta_0$, as explained in the main text.

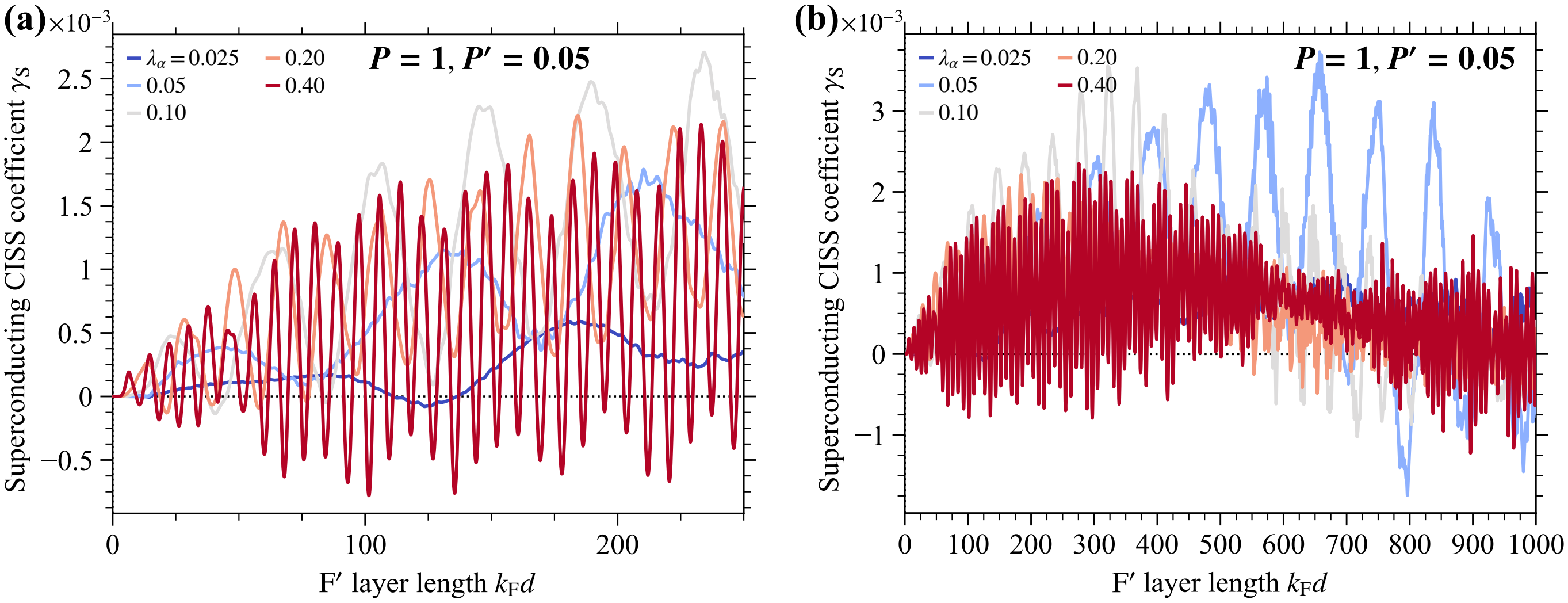


FIG. S2. (a) Calculated SCISS coefficients $\gamma_S(V = 1.02\Delta_0/e)$ vs dimensionless length $k_F d$ of the F$'$ tunneling region and for various indicated dimensionless SOC parameters $\lambda_\alpha$ ($\alpha k_F = 2\lambda_\alpha\mu$); the spin polarizations in F$'$ (F) are $P' = 0.05$ ($P = 1.0$), while the magnetization direction is again tilted by $\Theta = \pi/4$. Other parameters are $Z = 0.25$ and $V_0 = 0$. (b) Same as in (a) for a wider range of $k_F d$.

## II. SCISS EFFECT: DEPENDENCE ON THE LENGTH OF THE F$'$ TUNNELING REGION

The impact of the length $d$ of the F$'$ tunneling region on the superconducting SCISS effect becomes already partly visible in Figs. 3(b) and 4 of the main text, where we show the dependence of the SCISS coefficient $\gamma_S$ on the effective (i.e., dimensionless) F$'$ lengths $k_F d$ (for iron, $k_F \approx 8 \times 10^9\,\mathrm{m}^{-1}$ [S1]) and the magnetization direction. Going from atomically thin F$'$ links ($k_F d = 10^0$) to links with a length of 100 nm ($k_F d = 10^3$) boosts the maximal $\gamma_S$ from $10^{-11}$ to $10^{-3}$ at the realistic SOC splitting $\alpha k_F = 0.1\mu \sim 0.1\,\mathrm{eV}$ and spin polarizations $P = 0.25$, $P' = 0.05$.

Figure S2 presents the full scaling of $\gamma_S$ with $k_F d$ for different dimensionless SOC parameters $\lambda_\alpha$ (recall that the SOC splitting is $\alpha k_F = 2\lambda_\alpha\mu$, as introduced in the End Matter of the main text); panel (a) shows a zoom into the length region up to $k_F d = 250$, while panel (b) covers F$'$ lengths up to $k_F d = 1000$. The spin polarizations of the F and F$'$ regions are set to $P = 1.0$ (half-metallic left F electrode) and $P' = 0.05$, which lead to the maximal $\gamma_S$ in Fig. S1(b). As described in the main text, the interference of right- and left-propagating states inside the F$'$ tunneling region imprints pronounced *geometrical oscillations* [S2, S3] on $\gamma_S$, whose period strongly depends on the SOC and decreases (substantially) with increasing SOC. At small $k_F d$, large SOC usually induces a larger SCISS nonreciprocity; at large $k_F d$, however, the left- and right-propagating states spend a considerably longer time traversing the F$'$ tunneling region such that a weaker SOC can be even more beneficial to accumulate the largest nonreciprocity through interference. Note that the *maximal* conductance nonreciprocities are all of the order of $\Delta G \sim 10^{-3} G_0$ for the SOC parameters and F$'$ lengths considered here.

## III. SCISS EFFECT: DEPENDENCE ON BARRIERS AND FERMI-WAVE-VECTOR MISMATCH

As another knob to tune the geometrical oscillations of $\gamma_S$, and thereby the maximal SCISS nonreciprocity, the strength of the deltalike tunneling barriers at the F/F$'$ and F$'$/S interfaces can be varied. Recall that we assume, for simplicity, that both barriers are similar and have the same transparency $\tau = 1/(1 + Z^2)$ with the barrier parameter $Z = mV_B d_B/(\hbar^2 k_F)$. In Fig. S3(a), we show $\gamma_S$ vs $Z$ for the same parameters as in Fig. 3 of the main text, i.e., $P = 0.25$, $k_F d = 32$, $\alpha k_F = 0.1\mu$, $\Theta = \pi/4$, $V_0 = 0$, and for different $P' \leq P$. While the SCISS effect itself does, in general, not require a finite barrier strength to appear, there exists nevertheless an optimal barrier value $Z_{\text{opt.}}$ such that $\gamma_S$ is maximized. Scrutinizing Fig. S3(a) suggests that $Z_{\text{opt.}}$ depends on the spin polarization $P'$ of the tunneling region; at $P' = 0.05 \ldots 0.20$, $Z_{\text{opt.}} \approx 0.25$ (corresponding to a high transparency of $\tau \approx 0.94$, as achieved in recent experiments [S4, S5]), whereas the optimal barrier strength at $P' = 0.25\,(= P)$ is shifted to $Z_{\text{opt.}} \approx 0.50$ (indicating a smaller transparency of $\tau \approx 0.80$).

Similar to what has been discussed for a single-interface F/S junction with interfacial Rashba and Dresselhaus SOCs in Ref. [S6], the spin-flip transmission contributions to the conductance depend nonmonotonically on the barrier strength $Z$, with a maximum that is typically reached at small but finite $Z$. As mentioned in the main text, maximal spin-flip quasiparticle transmissions are desired to expose the tunneling particles to the largest possible skewness and spin asymmetry in the tunneling region, and thus boost the nonreciprocity. The non-monotonic $\gamma_S$ vs $Z$ behavior does therefore reflect the $Z$-dependence of the spin-flip

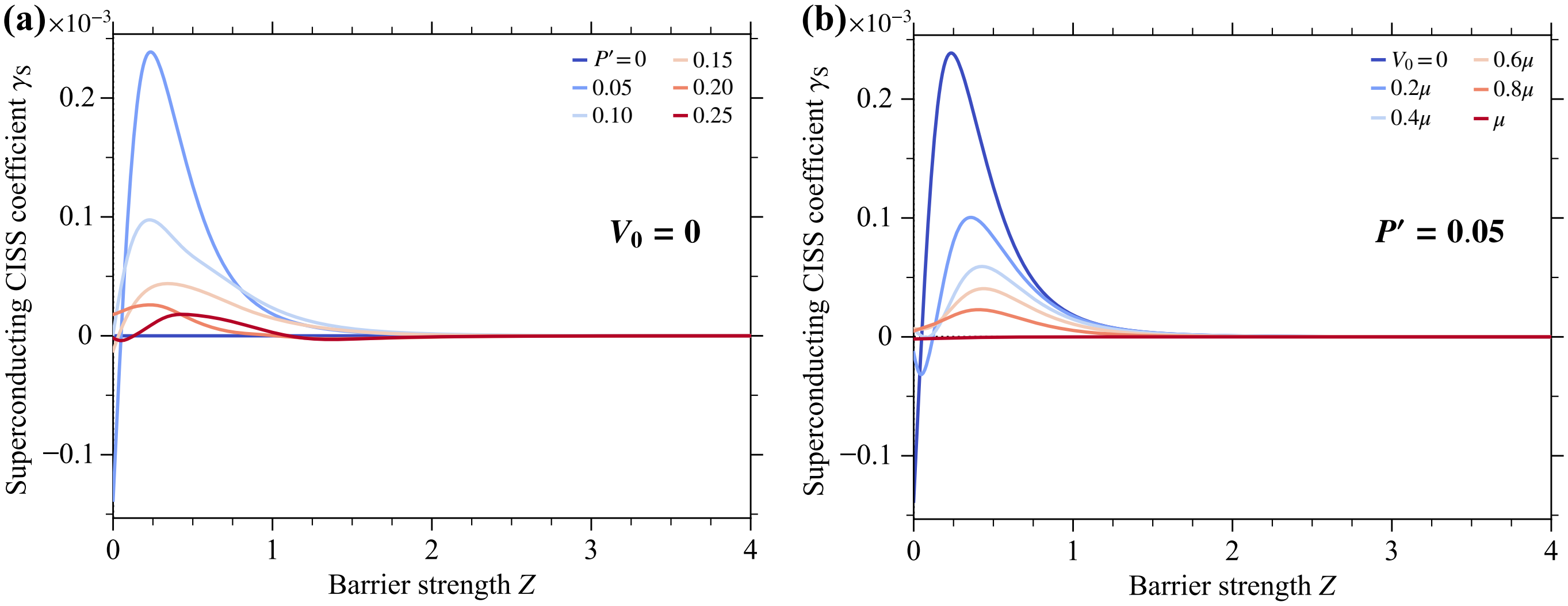


FIG. S3. (a) Calculated SCISS coefficients $\gamma_S(V = 1.02\Delta_0/e)$ vs interfacial barrier strength $Z$ (at the F/F′ and F′/S interfaces, respectively) for various indicated F′ spin polarizations $P'$. Other parameters are $P = 0.25$, $k_F d = 32$, $\alpha k_F = 0.1\mu$ (or equivalently, $\lambda_\alpha = 0.05$), $\Theta = \pi/4$, and $V_0 = 0$. (b) Same as in (a) keeping $P' = 0.05$ constant and considering instead various indicated uniform tunneling potentials $V_0$ inside the F′ tunneling region; tuning $V_0$ models different effective Fermi wave vectors in the F′ tunneling region and the F/S electrodes.

quasiparticle transmissions. Note that there is, however, an important difference between the chiral (out-of-plane) SOC studied in our work and the interfacial Rashba/Dresselhaus SOCs in Ref. [S6]; while interfacial SOC induces spin-flip scatterings only in the presence of a finite $Z$ (this is needed to induce scattering at all in that model), the chiral SOC in our case results in finite spin-flip contributions even at $Z = 0$ (recall that the skewness and asymmetric spin mixing in F′, discussed in Fig. 2 of the main text, does not require a special value of $Z$). As a consequence, $\gamma_S$ can be finite even at $Z = 0$. As a general trend, the SCISS effect disappears in the tunneling limit at $Z \gg 1$, which has to be expected as large interfacial barriers strongly suppress the quasiparticle transmissions as the crucial source of the effect.

For simplicity, we assume equal chemical potentials (i.e., Fermi wave vectors) and effective masses throughout the junction in the main text. The effect of different Fermi wave vectors in the F/S electrodes and the F′ tunneling region [S7, S8] can be mimicked considering a finite (constant) scalar tunneling potential $V_0$ in F′ (as introduced in the model section of the main text), which will effectively decrease the Fermi wave vector inside the tunneling region. Figure S3(b) illustrates the impact of finite $V_0$ on $\gamma_S(Z)$ for the same parameters as in Fig. S3(a) keeping additionally $P' = 0.05$ fixed. While a larger Fermi-wave-vector mismatch suppresses the SCISS nonreciprocity (as expected since larger Fermi-wave-vector mismatch suppresses again quasiparticle transmissions), the effect is nevertheless still well observable up to $V_0 < \mu$ (a simple estimate neglecting $P'$ and the SOC yields $p_{e(h)} \sim k_F\sqrt{1 - V_0/\mu} \approx 0.4k_F$ for the effective Fermi wave vector in F′ at $V_0 = 0.8\mu$). The optimal $Z_{opt.}$ for the interfacial barriers depends weakly on $V_0$ and the Fermi-wave-vector mismatch. We expect that the mismatch of effective masses in F/S and F′ will have a similar impact on $\gamma_S$, and that the SCISS effect should thus still be well observable in a real junction.

## IV. SUBGAP CONDUCTANCE FEATURES: MAAR AND TRIPLET PAIRING

After analyzing the detailed parameter dependencies of the SCISS effect, which is the key topic of our manuscript, we turn towards a brief discussion of interesting features of the bare conductance and the generation of spin-triplet Cooper pairs at subgap bias voltages through spin-flip ARs. For comparison with the single-interface F/S junction studied in Ref. [S6], we consider a junction with identical F and F′ regions, whose spin polarization is $P = P' = 0.40$, and an atomically thin F′ tunneling region with $k_F d = 5$. The interfacial barriers have a high transparency of $\tau = 1/(1 + Z^2) = 0.94$ (or equivalently, $Z = 0.25$), while $V_0 = 0$ (no Fermi-wave-vector mismatch); for the chiral SOC, we assume a slightly larger but still realistic value with a SOC spin splitting of $\alpha k_F = 2\lambda_\alpha\mu = 0.2\mu \sim 0.2\,\text{eV}$ (recall, e.g., the tellurium SOC splitting of about 0.25 eV [S9] mentioned in the main text).

Figures S4(a)–S4(c) show the total conductance spectra and the resolved contributions associated with spin-conserving (singlet) and spin-flip (triplet) ARs, respectively, for a rotation of the magnetization direction from the full out-of-plane ($\Theta = 0$; parallel to the chiral axis) to the in-plane ($\Theta = \pi/2$; perpendicular to the chiral axis) orientation. As long as the magnetization is aligned fully out-of-plane, and therefore already parallel to the spin direction favored also by the SOC field, spin-flip ARs are completely forbidden and the total subgap conductance is purely generated by spin-conserving ARs; formally, the absence of

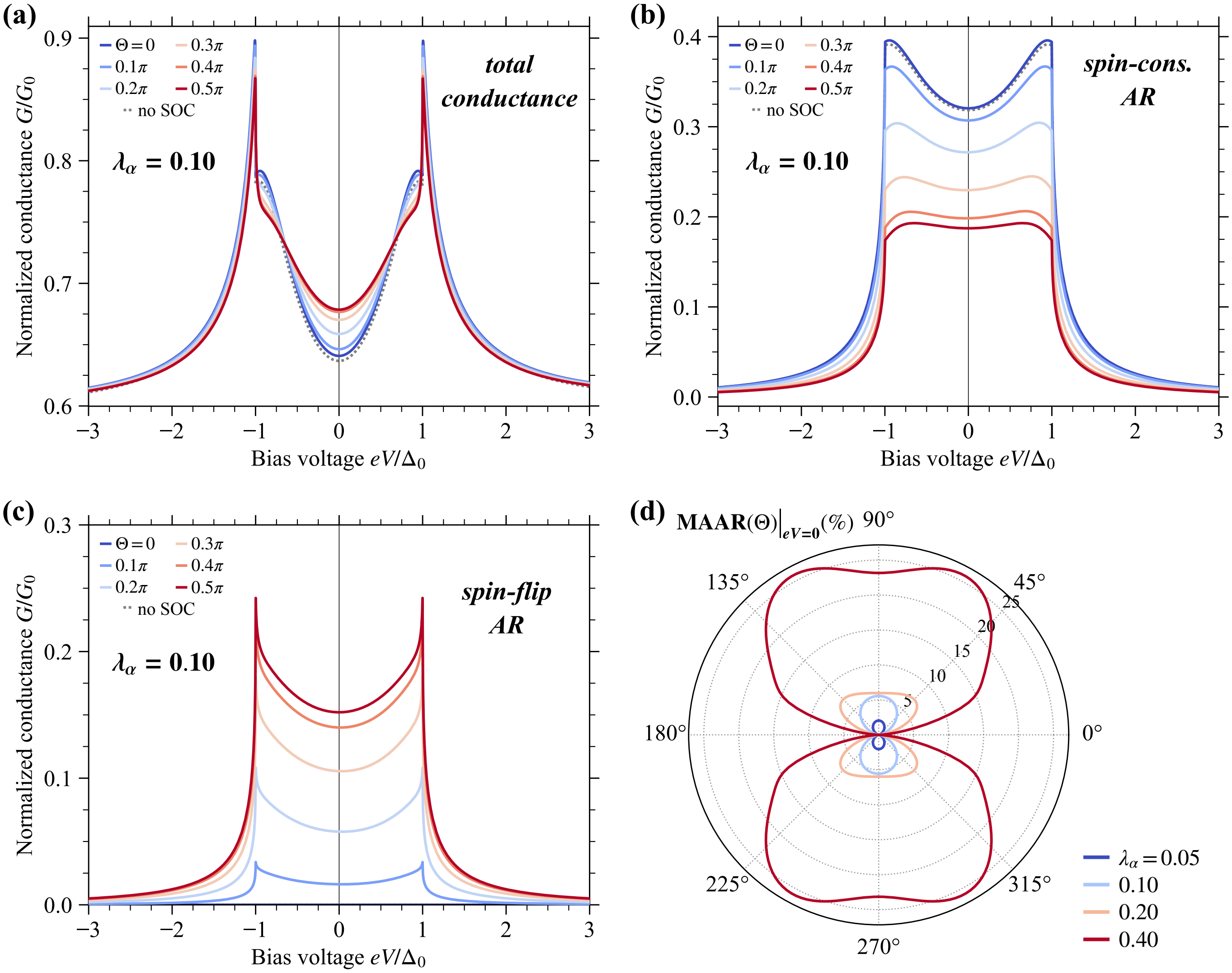


FIG. S4. (a) Calculated conductance spectra $G(V)$ for moderate spin polarizations $P = P' = 0.40$ and various indicated out-of-plane tilting angles $\Theta$ of the magnetization direction $\hat{\mathbf{m}}$. Other parameters are $\lambda_\alpha = 0.1$ (or equivalently, $\alpha k_\mathrm{F} = 0.2\mu$), $k_\mathrm{F} d = 5$, $Z = 0.25$, and $V_0 = 0$. For comparison, the gray dashed curve indicates the corresponding conductance spectrum in the absence of SOC ($\lambda_\alpha \propto \alpha = 0$). (b) Resolved spin-conserving AR contributions to the total conductance in (a). (c) Resolved spin-flip AR contributions to the total conductance in (a). (d) Calculated $\Theta$-dependence of the *zero-bias* out-of-plane magnetoanisotropic Andreev reflection, $\mathrm{MAAR}(\Theta)\big|_{eV=0} = \big(G(\Theta = 0) - G(\Theta)\big)/G(\Theta)\big|_{eV=0}$, for various indicated dimensionless SOC parameters $\lambda_\alpha$ ($\alpha k_\mathrm{F} = 2\alpha\mu$). Other parameters are the same as in (a).

spin mixing can also be seen in the BdG Hamiltonian [cf. Eq. (1) of the main text], where the magnetic and SOC parts (both are proportional to the $\hat{\sigma}_z$ Pauli matrix in this case) commute. Spin-flip ARs are induced when the magnetization gets tilted from the out-of-plane alignment (such that magnetic and SOC parts in the Hamiltonian no longer commute) and become maximal when the magnetization of the ferromagnets is exactly perpendicular to the chiral axis, similar to the interfacial SOC in the single-interface F/S case; spin-conserving ARs are suppressed with an increasing spin-flip contribution, as imposed by the conservation of probability flux. The total conductance reflects the competition between enhanced spin-flip and suppressed spin-conserving ARs; at zero bias, the conductance therefore monotonically increases when rotating $\Theta$ from $\Theta = 0$ to $\Theta = \pi/2$, while at finite bias—in particular, close to the gap edge—the suppression of spin-conserving ARs dominates and the total conductance can also decrease when rotating the magnetization direction. Note that the amplitude of the finite-bias conductance peak at $eV = \Delta_0$ depends no longer only on the spin polarization as in the F/S case [S6, S10], but decreases now also with increasing $\Theta$ due to the SOC field that is no longer only present in the interfacial plane but directly couples spin to the transport direction instead.

The strong sensitivity of the *zero-bias conductance* to even small changes of any parameter, such as the magnetization direction, can be particularly well probed by means of the *magnetoanisotropic Andreev reflection* $\mathrm{MAAR}(\Theta)\big|_{eV=0} = \big(G(\Theta = 0) - G(\Theta)\big)/G(\Theta)\big|_{eV=0}$, which measures the relative change of the conductance when the magnetization is rotated starting from

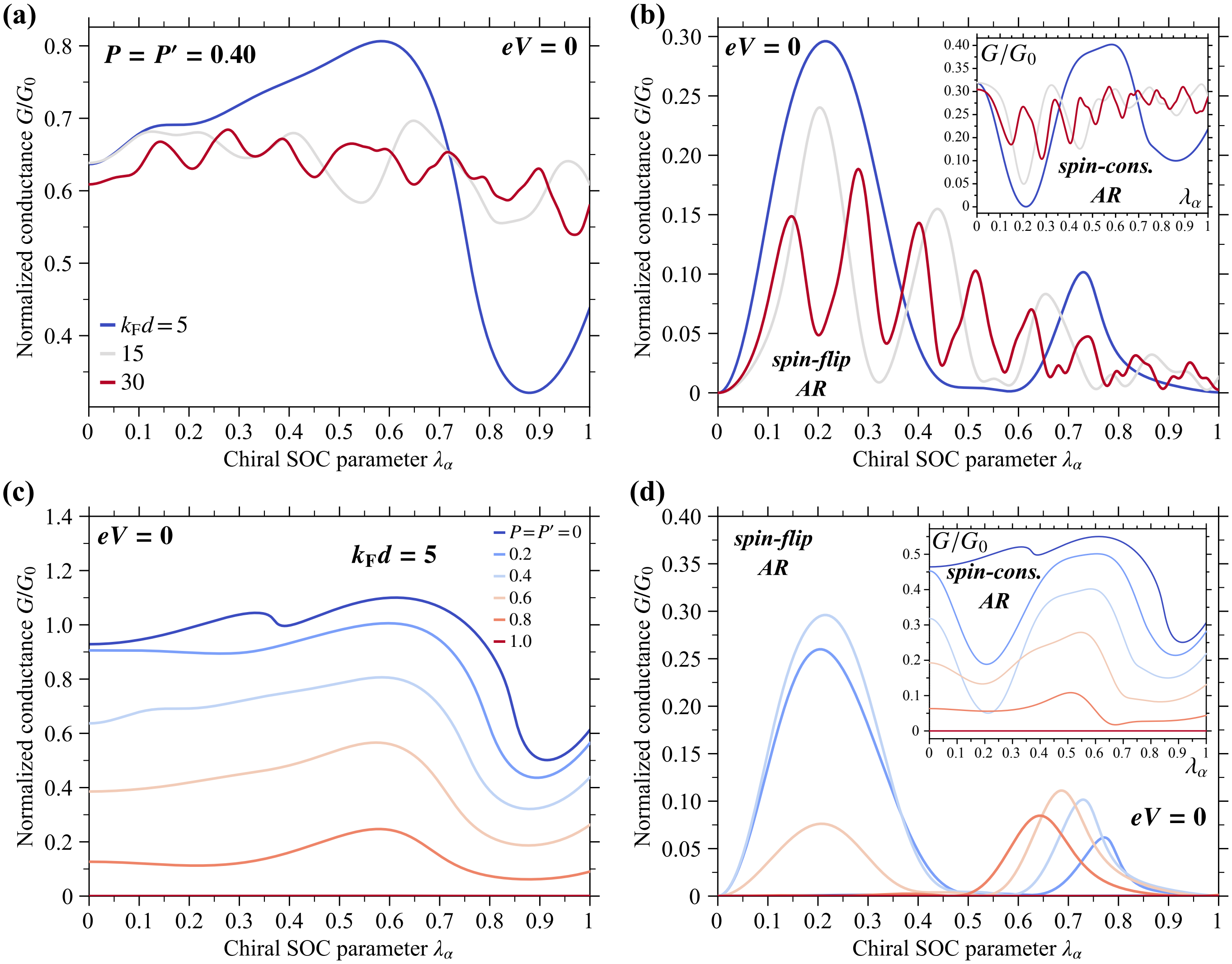


FIG. S5. (a) Calculated dependence of the zero-bias conductance on the dimensionless SOC parameter $\lambda_\alpha$ ($\alpha k_F = 2\lambda_\alpha \mu$) for various indicated dimensionless F′ lengths $k_F d$ and moderate spin polarizations $P = P' = 0.40$ at in-plane magnetization direction ($\Theta = \pi/2$). (b) Resolved spin-flip AR (spin-conserving AR in the inset) contributions to the total conductance in (a). (c) Calculated dependence of the zero-bias conductance on $\lambda_\alpha$ for various indicated spin polarizations $P = P'$ at $k_F d = 5$. (d) Resolved spin-flip AR (spin-conserving AR in the inset) contributions to the total conductance in (c). In all panels, the barrier and tunneling-potential parameters are $Z = 0.25$ and $V_0 = 0$, respectively.

the out-of-plane orientation and illustrated in Fig. S4(d) for different SOC parameters. The $C_{2v}$-symmetric MAAR monotonically increases with increasing SOC, reaching a maximal MAAR of about 25 % at a large SOC splitting of $\alpha k_F = 2\lambda_\alpha \mu = 0.8\mu \sim 0.8\,\mathrm{eV}$, which is about one order of magnitude larger than the MAAR found due to interfacial Rashba/Dresselhaus SOCs in single-interface F/S junctions for comparable parameters [S6] (i.e., we need to take $Z \to 0$ and $\lambda_\alpha = 0.5 \to 1.0$ in Ref. [S6]). Note that the maximal MAAR occurs when the magnetization is fully perpendicular to the chiral axis ($\Theta = \pi/2$) at SOC parameters $\lambda_\alpha \lesssim 0.1$ ($\alpha k_F \lesssim 0.2\mu \sim 0.2\,\mathrm{eV}$), corresponding to the monotonically increasing spin-flip ARs presented in Fig. S4(c); at larger $\lambda_\alpha$ (or even more pronounced at larger $k_F d$), the geometrical oscillations of the conductance—similar to what we discussed for the $\gamma_S$ nonreciprocity above—imprints a more complex angular dependence on the conductance contributions owing to interferences of right- and left-propagating states, and the optimal magnetization-tilting angle to produce the largest spin-flip AR contribution is shifted to angles between $\Theta = 0$ and $\Theta = \pi/2$, as visible in the orange and red curves in Fig. S4(d).

The geometrical oscillations are illustrated in more detail for the zero-bias conductance as a function of the dimensionless SOC parameter $\lambda_\alpha$ for different F′ lengths $k_F d$ (at fixed spin polarization $P = P' = 0.40$ as in Fig. S4) and for different spin polarizations $P = P'$ (at fixed $k_F d = 5$) in Figs. S5(a)–(b) and S5(c)–(d), respectively; the magnetization direction is perpendicular to the chiral axis ($\Theta = \pi/2$), which leads to the largest spin-flip AR contribution and triplet pairing for atomically thin F′ tunneling regions at realistic SOC strengths $\lambda_\alpha \lesssim 0.1$ [recall Fig. S4(c)]. Interestingly, this large spin-flip AR contribution at atomically thin $k_F d = 5$ occurs mostly at moderate spin polarizations of $P = P' = 0.20$ and $P = P' = 0.40$, whereas spin-flip ARs are completely

forbidden in nonmagnetic junctions ($P = P' = 0$) and strongly suppressed in the half-metallic limit ($P = P' = 1.0$); the latter is in stark contrast to interfacial SOC in single-interface F/S junctions [S6], where spin-flip ARs clearly boost the zero-bias conductance in the half-metallic limit. The essential difference is the additional spin-polarized $F'$ tunneling region in our case, which suppresses all transport (spin-conserving *and* spin-flip ARs) in the half-metallic limit ($P' = 1.0$); at $P' = 0$ (nonmagnetic link) and $P = 1.0$ (half-metallic F electrode), we recover the scenario similar to the single-interface F/S junctions.

---


[S1] I. Martínez, P. Högl, C. González-Ruano, J. P. Cascales, C. Tiusan, Y. Lu, M. Hehn, A. Matos-Abiague, J. Fabian, I. Žutić, and F. G. Aliev, Interfacial Spin-Orbit Coupling: A Platform for Superconducting Spintronics, Phys. Rev. Appl. **13**, 014030 (2020).

[S2] M. Božović and Z. Radović, Coherent effects in double-barrier ferromagnet/superconductor/ferromagnet junctions, Phys. Rev. B **66**, 134524 (2002); Phys. Rev. B **71**, 229901(E) (2005).

[S3] A. Costa and J. Fabian, Superconducting triplet pairings and anisotropic magnetoresistance effects in ferromagnet/superconductor/ferromagnet double-barrier junctions, Phys. Rev. B **104**, 174504 (2021).

[S4] C. Baumgartner, L. Fuchs, A. Costa, S. Reinhardt, S. Gronin, G. C. Gardner, T. Lindemann, M. J. Manfra, P. E. Faria Junior, D. Kochan, J. Fabian, N. Paradiso, and C. Strunk, Supercurrent rectification and magnetochiral effects in symmetric Josephson junctions, Nat. Nanotechnol. **17**, 39 (2022).

[S5] A. Costa, C. Baumgartner, S. Reinhardt, J. Berger, S. Gronin, G. C. Gardner, T. Lindemann, M. J. Manfra, J. Fabian, D. Kochan, N. Paradiso, and C. Strunk, Sign reversal of the Josephson inductance magnetochiral anisotropy and 0–$\pi$-like transitions in supercurrent diodes, Nat. Nanotechnol. **18**, 1266 (2023).

[S6] P. Högl, A. Matos-Abiague, I. Žutić, and J. Fabian, Magnetoanisotropic Andreev Reflection in Ferromagnet-Superconductor Junctions, Phys. Rev. Lett. **115**, 116601 (2015); Phys. Rev. Lett. **115**, 159902(E) (2015).

[S7] I. Žutić and O. T. Valls, Spin-polarized tunneling in ferromagnet/unconventional superconductor junctions, Phys. Rev. B **60**, 6320 (1999).

[S8] I. Žutić and O. T. Valls, Tunneling spectroscopy for ferromagnet/superconductor junctions, Phys. Rev. B **61**, 1555 (2000); Phys. Rev. B **61**, 14845(E) (2000).

[S9] K. Nakayama, M. Kuno, K. Yamauchi, S. Souma, K. Sugawara, T. Oguchi, T. Sato, and T. Takahashi, Band splitting and Weyl nodes in trigonal tellurium studied by angle-resolved photoemission spectroscopy and density functional theory, Phys. Rev. B **95**, 125204 (2017).

[S10] R. J. Soulen Jr., Measuring the Spin Polarization of a Metal with a Superconducting Point Contact, Science **282**, 85 (1998).



\end{document}